\documentclass[a4paper,12pt]{article}
\usepackage{jheppub}
\usepackage{mathrsfs}
\usepackage{amsmath, amsthm, amssymb}
\usepackage{amsfonts}
\usepackage{dsfont}
\usepackage{braket}
\usepackage{tensor}
\usepackage{tikz}
\usepackage[many]{tcolorbox}

\newtcolorbox{empheqboxed}{colback=gray!30,
 colframe=white,
 width=\textwidth,
 sharpish corners,
 top=-2mm, 
 bottom=0pt
}
\usepackage{enumitem}

\usetikzlibrary{calc,decorations.markings}
\usetikzlibrary{decorations.pathmorphing}
\usetikzlibrary{shapes,backgrounds}
\usetikzlibrary{fadings}
\usetikzlibrary{cd}
\usetikzlibrary{decorations.pathreplacing,calligraphy}
\usetikzlibrary{hobby}

\tikzset{
  partial ellipse/.style args={#1:#2:#3}{
    insert path={+ (#1:#3) arc (#1:#2:#3)}
  }
}

\tikzset{
  every overlay node/.style={
    draw=black,fill=white,rounded corners,anchor=north west,
  },
}

\tikzfading
[
  name=fade out,
  inner color=transparent!0,
  outer color=transparent!100
]

\newcommand{\tr}[1]{\text{Tr}\left(#1\right)}

\title{\boldmath 2D Yang-Mills, topological string theory and the AdS/CFT correspondence}

\author[a]{Matthias~R.~Gaberdiel,}
\author[b]{Bob~Knighton,}
\author[c]{and Kiarash~Naderi}
\affiliation[a]{Institut f\"{u}r Theoretische Physik, ETH Z\"{u}rich, Wolfgang-Pauli-Strasse 27, 8093 Z\"{u}rich, Switzerland}
\affiliation[b]{Department of Theoretical Physics, CERN, 1211 Meyrin, Switzerland}
\affiliation[c]{Abdus Salam Centre for Theoretical Physics, The Blackett Laboratory,
Imperial College London, Prince Consort Road, London, SW7 2AZ, UK}

\emailAdd{gaberdiel@itp.phys.ethz.ch}
\emailAdd{robert.ivan.knighton@cern.ch}
\emailAdd{k.naderi@ic.ac.uk}

\abstract{The large-$N$ limit of two-dimensional Yang–Mills (YM) theory with gauge group $\mathrm{SU}(N)$ has long been known to be closely related to perturbative string theory. 2D YM theory admits a $1/N$ expansion whose coefficients can be organised into topological data of branched covering maps. We construct a topological string theory whose genus expansion recovers the $1/N$ expansion of free chiral 2D YM theory by relating the latter to a deformation of a symmetric product orbifold. We further show how this topological string theory can be understood in terms of a worldsheet sigma model on $\text{AdS}_3$ in the limit of zero string tension, providing a holographic realisation of the worldsheet dual of 2D YM theory.}

\begin{document}

\maketitle

\section{Introduction}

Since 't Hooft's discovery \cite{tHooft:1973alw} that large-$N$ gauge theories admit a topological expansion in $1/N$, one of the central driving forces in string theory has been to find a dual worldsheet description of large-$N$ gauge theories. For general large-$N$ gauge theories, such as ordinary Yang-Mills theory in four dimensions, this realisation is still out of reach, and most progress has been made on the study of simplified models of strong interactions, often accompanied by supersymmetry, which still maintain features of quantum chromodynamics (QCD) theory \cite{Gross:1973id,Politzer:1973fx}. The most well-understood of these simplified models is $\mathcal{N}=4$ super Yang-Mills theory, whose large-$N$ limit is dual to superstring theory on $\text{AdS}_5\times\text{S}^5$ \cite{Maldacena:1997re}.

Another particularly simple example is bosonic two-dimensional Yang-Mills theory (2D YM) without matter. In many ways, this theory is even simpler than $\mathcal{N}=4$ super Yang-Mills theory, as it is nearly a topological theory -- it has no propagating degrees of freedom, and its observables are invariant under area-preserving diffeomorphisms. In fact, the partition function and correlators have been computed exactly in \cite{Migdal:1975zg,Witten:1991we,Gross:1992tu}. Such observables retain non-trivial dependence on the topology of the underlying surface, and the large-$N$ expansion admits a description in terms of the combinatorics of maps from some Riemann surface $\Sigma$ to the surface that the theory is defined on \cite{Gross:1992tu,Gross:1993hu,Gross:1993yt}. Therefore, it provides an example where the gauge theory does not possess supersymmetry, yet the observables are non-trivial and the dual worldsheet theory must reproduce them.

The combinatorial description of $2$D YM is simplest in the so-called `chiral' sector \cite{Gross:1992tu,Gross:1993hu}, whose $1/N$ expansion is described in terms of \textit{holomorphic} maps from the worldsheet into space-time, taking the schematic form
\begin{equation}
\log Z_{\text{YM}}^{+}=\sum_{g=0}^{\infty}\left(\frac{1}{N}\right)^{2g-2}\sum_{\gamma:\Sigma\to \Sigma_T}\mathcal{A}_{\gamma}(\lambda A)\ .
\end{equation}
The sum is over the genera $g$ of the worldsheet, as well as the space of topologically distinct branched covering maps $\gamma:\Sigma\to\Sigma_T$, $\Sigma_T$ being the space-time of 2D Yang-Mills theory. The amplitude $\mathcal{A}_{\gamma}$ depends only on the covering map $\gamma$, the `t Hooft coupling $\lambda$, and the area $A$ of $\Sigma_T$ with a given metric.

Since the original works of Gross and Taylor \cite{Gross:1992tu,Gross:1993hu,Gross:1993yt}, several proposals have been put forward for worldsheet theories that produce the correct $1/N$ expansion \cite{Horava:1993aq,Horava:1995ic,Cordes:1994sd,Cordes:1994fc,Vafa:2004qa,Aganagic:2004js,Aharony:2023tam,Aharony:2025owv,Benizri:2025xmz,Komatsu:2025sqo,Komatsu:2025dqv}. While the details of these proposals differ, the general approach is much the same: a worldsheet theory based on maps $\Sigma\to\Sigma_T$ is constructed whose correlators localise onto the space of branched covering maps. The amplitudes $\mathcal{A}_{\gamma}(\lambda A)$ are then computed from the string side in each fixed topological sector.

While these approaches have been successful at computing the $1/N$ expansion, the resulting worldsheet theories seem far removed from more standard examples of gauge/string duality. The string duals to higher-dimensional gauge theories are typically holographic in the sense that the space-time can be realised as the conformal boundary of some higher-dimensional manifold where the dual string theory lives. This raises a natural question: is there a holographic description of 2D Yang-Mills theory?

A hint towards the answer to this question comes from the study of symmetric product orbifold CFTs. These are CFTs built from a `seed' CFT $X$ by taking $n$ copies of $X$ and gauging the resulting permutation symmetry:
\begin{equation}
\text{Sym}^n(X)=(X\times\cdots \times X)/S_n\ .
\end{equation}
Just as in the case of 2D Yang-Mills, partition functions and correlation functions of $\text{Sym}^n(X)$ admit topological expansions in terms of branched covering maps, which should be dual to string worldsheets in a holographic description. In the specific case of $X=\mathbb{T}^4$, the worldsheet dual is explicitly known to be type IIB string theory on $\text{AdS}_3\times\text{S}^3\times\mathbb{T}^4$ in the limit that the string length and the AdS radius coincide \cite{Eberhardt:2018ouy,Eberhardt:2019ywk}. In this tensionless limit, one can think of the string worldsheet as becoming glued to the conformal boundary of $\text{AdS}_3$, and the mapping of the worldsheet onto the conformal boundary $\partial\text{AdS}_3$ realises the branched covering maps appearing in the correlation functions of the symmetric product CFT \cite{Eberhardt:2019ywk,Dei:2020zui,Lunin:2001pw,Eberhardt:2025sbi}.

In this paper, we use the similarity between 2D Yang-Mills theory and symmetric product orbifolds to provide an analogous construction of the string dual to free chiral 2D Yang-Mills as a `tensionless' string theory propagating in $\text{AdS}_3$. We will start by studying the simplest of symmetric product CFTs, namely the `trivial' symmetric product orbifold, obtained by taking the seed theory $X$ to be the trivial CFT with only the vacuum in its spectrum. Just like 2D YM, its partition functions and correlation functions compute purely combinatorial data of branched covering maps.\footnote{Equivalently, one can think of the trivial symmetric orbifold as the $2$D Dijkgraaf-Witten $S_n$ gauge theory \cite{Dijkgraaf:1989pz}, see also  \cite{Gunningham:2012qy,deMelloKoch:2011uq,Benizri:2024mpx,Benizri:2025bok,Bintanja:2026vkr} for previous work making use of the trivial symmetric product orbifold CFT.} In fact, we will show (also see \cite{Benizri:2025xmz}) that there exists a Ricci scalar deformation of the trivial symmetric product orbifold in such a way that it precisely reproduces the Gross-Taylor expansion of chiral 2D YM theory at vanishing `t Hooft coupling. This leaves us with a precise relationship between the two two-dimensional theories:
\begin{equation*}
\text{Free chiral 2D YM}\Longleftrightarrow\text{Deformed trivial symmetric product orbifold}\ .
\end{equation*}
Next, we construct a perturbative string theory that is exactly dual to the trivial symmetric product orbifold. The underlying worldsheet theory is obtained by taking the infinite-curvature limit of a bosonic sigma model on $\text{AdS}_3$. We show that the resulting worldsheet CFT has an accidental twisted $\mathcal{N}=(2,2)$ supersymmetry, and thus can be quantised as a topological string. This gives us the duality:
\begin{equation*}
\text{Trivial symmetric product orbifold}\Longleftrightarrow\text{Topological AdS}_3\text{ string}\ .
\end{equation*}
Finally, we construct the worldsheet dual of the Ricci scalar deformation of the symmetric product orbifold. Given that
the symmetric orbifold deformation involves also multi-cycle terms, the corresponding worldsheet deformation is actually non-local, and we shall comment on this in Section~\ref{sec:4.6}. This leads us to propose the duality
\begin{equation*}
\text{Free chiral 2D YM}\Longleftrightarrow\text{Deformed topological AdS}_3\text{ string}\ .
\end{equation*}

\subsection{Comparison to previous work} 

Given that several approaches for constructing a worldsheet dual to 2D YM have been pursued in the literature, let us close this section by summarising some of the previous results and explaining how our analysis is related to them.

\paragraph{Ho\v{r}ava (1993) \cite{Horava:1993aq,Horava:1995ic} and Aharony--Kundu--Sheaffer (2024) \cite{Aharony:2023tam,Aharony:2025owv}:} The first concrete proposal was made by Ho\-\v{r}a\-va, who suggested that the worldsheet theory should be a novel \textit{rigid} topological string theory for which the path integral localises to harmonic maps $f:\Sigma\to\Sigma_T$. (This is to be contrasted with a conventional  topological A-model, whose path integrals localise to holomorphic maps.) Ho\v{r}ava argued that the resulting sigma model reproduces the large-$N$ expansion of full 2D Yang-Mills (at the free point), by showing that both sides compute the orbifold Euler characteristic of the moduli space of extremal area maps from $\Sigma$ to $\Sigma_T$.

Ho\v{r}ava's rigid topological string was later recast in a Polyakov-like formulation in \cite{Aharony:2023tam}, where a microscopic description was given that allows for explicit covariant calculations. In particular, it was argued in  \cite{Aharony:2025owv} (both on formal grounds and explicitly in some special cases) that the worldsheet path integral (including Wilson loop insertions) reproduces that of 2D Yang-Mills theory in the free limit.

\paragraph{Cordes--Moore--Ramgoolam (1997) \cite{Cordes:1994sd,Cordes:1994fc}:} A different topological string description for \textit{chiral} 2D Yang-Mills theory on a surface $\Sigma_T$  was proposed in \cite{Cordes:1994sd,Cordes:1994fc}. Their construction is built from a topological sigma model on $\Sigma_T$ coupled to a system of so-called `cofields'. The corresponding path integral can then be written in terms of the orbifold Euler characteristic of the space of holomorphic maps to $\Sigma_T$, and this reproduces indeed the partition function of free chiral $\text{SU}(N)$ Yang-Mills theory on a surface $\Sigma_T$, as follows from the earlier analysis of \cite{Gross:1992tu,Gross:1993hu}.

\paragraph{Vafa (2004) \cite{Vafa:2004qa}:} In a somewhat independent development, chiral $2$D YM theory on the torus with gauge group $\text{U}(N)$ was related to the perturbative topological A-model on a class of non-compact Calabi-Yau threefolds \cite{Vafa:2004qa}. More specifically, Vafa used the Ooguri-Strominger-Vafa (OSV) \cite{Ooguri:2004zv} conjecture to relate the modulus squared of the topological string partition function to a supersymmetric $4$D BPS black hole partition function that is computed using a D-brane worldvolume theory. He then constructed a topological string theory for which the brane theory reduces to bosonic $2$D YM with gauge group $\text{U}(N)$ on $\mathbb{T}^2$. The generalisation to other Riemann surfaces was studied in \cite{Aganagic:2004js}, leading to a correspondence between a topological string theory and $q$-deformed $2$D YM theory.

\paragraph{Benizri--Troost (2025) \cite{Benizri:2025xmz}:} Another direction was pursued in \cite{Benizri:2025xmz} by framing the problem in terms of the known correspondence between Gromov-Witten theory and Hurwitz theory with completed cycles \cite{Okounkov:2002cja}. They applied this result to the case of the `Hurwitz TFT' (the trivial symmetric orbifold) and its dual Gromov-Witten theory.  (Chiral) 2D Yang-Mills is recovered by adding a deformation to the Hurwitz TFT,  and the dual string theory is then obtained as a deformed Gromov-Witten theory. 

\paragraph{Komatsu--Maity (2025) \cite{Komatsu:2025sqo,Komatsu:2025dqv}:} Finally, a more direct approach was used in \cite{Komatsu:2025sqo} to describe the worldsheet theory dual to chiral 2D Yang-Mills on a torus $\Sigma_T$ at finite `t Hooft coupling. In their approach one starts with a sigma model with  target surface $\Sigma_T$ and adds to it a composite linear dilaton $\Phi=\log|\partial X|^2$, where $X$ is the complex coordinate on $\Sigma_T$. This term is required to yield a critical worldsheet theory of central charge $c=26$. As evidence for the correspondence, they explicitly matched the torus partition functions on both sides, as well as Wilson-loop expectation values in 2D Yang-Mills \cite{Komatsu:2025sqo,Komatsu:2025dqv}.
\medskip

Our approach is closest in spirit to what was done in \cite{Benizri:2025xmz} in that we also describe 2D chiral Yang-Mills in terms of a deformed trivial symmetric orbifold theory. Our construction of the dual worldsheet theory, on the other hand, is inspired by the AdS/CFT correspondence, and thus has a rather different flavour from Gromov-Witten theory. In particular, the underlying (undeformed) theory has an explicit description in terms of free fields.

\subsection{Outline of the paper} 

We begin in Section~\ref{sec:review}  by reviewing aspects of 2D Yang-Mills theory (Section~\ref{sec:ym-review}--\ref{sec:ym-corr})  and the symmetric product orbifold (Section~\ref{sec:symm-review}). More specifically, we explain in Section~\ref{sec:ym-review} how the Gross-Taylor $1/N$ expansion of 2D Yang-Mills allows us to write the partition function as a sum over branched covers, and how a similar formulation also exists for the correlation functions, see Section~\ref{sec:ym-corr}. Similar branched covering maps also appear in the context of the symmetric orbifold, as we review in Section~\ref{sec:symm-review}. In Section \ref{sec:qft-relation}, we then explain how these two theories are related to each other. More specifically, we show in Section~\ref{sec:symm-to-ym} how the 2D YM partition function can be written in terms of a deformation of the trivial symmetric orbifold partition function, and the converse direction is explained in Section~\ref{sec:ym-to-symm}. We also study the analogous relation for the correlation functions, see Section~\ref{sec:ym-and-symm-corr}. In Section~\ref{sec:worldsheet}, we introduce our worldsheet theory. Starting with a bosonic string theory on $\text{AdS}_3$, we show that its zero-radius limit is well-behaved on the worldsheet, and that the resulting sigma model can be quantised as a topological string, see Section~\ref{sec:holographic}. We also discuss the worldsheet interpretation of the deformation considered in Section~\ref{sec:qft-relation} relating the symmetric product orbifold to free chiral $2$D Yang-Mills. In Section~\ref{sec:checks}, we provide evidence, via explicit computations, that this worldsheet theory is indeed dual to the trivial symmetric orbifold. We conclude in Section \ref{sec:conclusions} with a brief summary and a list of interesting directions for future research. There are three appendices where we have collected some of the more technical calculations.

\section{2D Yang-Mills theory and the symmetric orbifold} \label{sec:review}
In this section, we briefly review $2$D Yang-Mills (YM) theory and symmetric orbifold theories. More specifically, we review pure $2$D YM theory defined on a Riemann surface, its partition function and correlators, as well as their relation to covering maps following \cite{Migdal:1975zg,Gross:1992tu,Gross:1993hu,Gross:1993yt,Cordes:1994fc,Cordes:1994sd}. We also discuss how symmetric orbifold correlators can be calculated in terms of covering maps \cite{Lunin:2000yv}.

\subsection{2D YM partition function} \label{sec:ym-review}
We consider $\text{SU}(N)$ $2$D YM theory defined on a Riemann surface $\Sigma_T$ with genus $G$ and a given metric $h$:
\begin{equation} \label{eq:ym-action}
  S_{\text{YM}} = \frac{1}{4 g^2_{\text{YM}}} \int_{\Sigma_T} \text{d}^2 x \, \sqrt{h} \, \tr{F_{\mu\nu} F^{\mu\nu}} \ ,
\end{equation}
where $F=\text{d}\mathcal{A}-i\mathcal{A}\wedge\mathcal{A}$ is the field strength and $g_{\text{YM}}$ is the YM coupling. $2$D YM has no local degrees of freedom. However, it is still non-trivial provided that $\Sigma_T$ is compact. One way of seeing this is by calculating the partition function, which has been exactly computed \cite{Migdal:1975zg,Rusakov:1990rs,Gross:1992tu},
\begin{equation} \label{eq:pt-fn-formula}
Z_{\text{YM}}(G,\lambda A,N) = \sum_R (\dim R)^{2-2G} \exp{\Big[-\frac{\lambda A}{2 N} C_2(R)\Big]} \ .
\end{equation}
Here $\lambda=N g_{\text{YM}}^2$ is the `t Hooft coupling, and $A$ is the area of $\Sigma_T$ computed using the metric $h$. The sum runs over all irreducible representations $R$ of the gauge group $\text{SU}(N)$, and $C_2(R)$ and $\dim R$ denote an appropriately normalised quadratic Casimir and the dimension of $R$, respectively. We will be interested in the large-$N$ limit of this theory where 
\begin{equation} \label{eq:large-n-limit}
    \lambda = N g^2_{\text{YM}} = \text{fixed} \ , \quad N\rightarrow \infty \ .
\end{equation}
In the following, we will focus on `chiral' $2$D YM with  `t~Hooft coupling $\lambda=0$ \cite{Gross:1993hu,Cordes:1994sd}, and occasionally refer to it as topological chiral $2$D YM. To explain the qualifier `chiral' recall that the irreducible representations $R$ of $\text{SU}(N)$ in \eqref{eq:pt-fn-formula} are in one-to-one correspondence with Young diagrams $Y_R$. Here the fundamental representation corresponds to a single box, while the anti-fundamental representation involves $N-1$ boxes.  (It appears in the $(N-1)$st tensor power of the fundamental representation.) In the large-$N$ limit \eqref{eq:large-n-limit}, the anti-fundamental representation effectively becomes an independent representation, and one can restrict oneself to the representations that appear in tensor powers of the fundamental; this is what is usually referred to as `chiral' 2D YM. We will denote the corresponding chiral partition function by $Z^+_{\text{YM}}(G,\lambda A,N)$.

The partition function of chiral $2$D YM has been studied in detail in \cite{Gross:1993hu,Cordes:1994sd}. In order to express the result in a compact form, we begin by noting that the dimension of a representation $R_n$ of ${\rm SU}(N)$ whose associated Young diagram $Y_{R_n}$ has $n$ boxes is given by  \cite{Gross:1993yt,Cordes:1994fc,Cordes:1994sd}
\begin{equation}\label{2.4}
\dim{R_n}=\frac{N^n}{n!}\chi_{Y_{R_n}}(\Omega_n) \ ,
\end{equation}
where $\chi_{Y_{R_n}}$ is the character of the corresponding $S_n$ representation, which we denote as $Y_{R_n}$. Furthermore, $\Omega_n$ is an element in the group algebra of $S_n$
\begin{equation} \label{eq:omega-n}
\Omega_n=\sum_{\sigma \in S_n} \left(\frac{1}{N}\right)^{b(\sigma)} \sigma \ .
\end{equation}
Here, as throughout, we shall use the notation that for $v\in S_n$, we denote by $c(v)$ the number of cycles of $v$ in $S_n$ (including cycles of length $1$), while $b(v)$ is defined by $b(v)=n-c(v)$.\footnote{For instance, if $v\in S_n$ has $f$ cycles with length $w_j$ (including all the cycles of length $1$), then $c(v)=f$ and $b(v) = \sum_{j=1}^f (w_j-1)$.} Substituting \eqref{eq:omega-n} back into eq.~\eqref{eq:pt-fn-formula} with $\lambda=0$ and using Schur's lemma, one gets \cite{Cordes:1994fc,Cordes:1994sd}
\begin{equation} \label{eq:delta-ym}
Z^+_{\text{YM}}(G,0,N) = \sum_{n=0}^{\infty} \sum_{s_j,t_j\in S_n} \frac{N^{n(2-2G)}}{n!} \delta\left(\Omega_n^{2-2G} \prod_{l=1}^G s_l t_l s_l^{-1} t_l^{-1}\right) \ ,
\end{equation}
where $\delta$ is the $S_n$ delta-function, see Appendix~\ref{app:YMpart} for a derivation. For the case when $G>1$, we need to make sense of $\Omega_n^{-1}$, and we define it algebraically as  \cite{Gross:1993yt,Cordes:1994sd}
\begin{equation} \label{eq:omega-inverse-formula}
\Omega^{-1}_{n} = \sum_{k=0}^{\infty} \sum_{v_1,\cdots,v_k \in S_n-\{1\}} (-1)^{k} N^{-\sum_{j=1}^{k} b(v_j)} v_1 \cdots v_k \ ,
\end{equation}
where the term $k=0$ is understood as $1$. Substituting \eqref{eq:omega-inverse-formula} back into eq.~\eqref{eq:delta-ym}, we get for the case $G>1$ 
\begin{align} \label{eq:ym-g>1}
Z^+_{\text{YM}}(G,0,N) = \sum_{n=0}^{\infty} \prod_{i=1}^{2G-2} \sum_{k_i=0}^{\infty}  & (-1)^{k_i} 
\sum_{v^i_1,\ldots v^i_{k_i} \in S_n-\{1\}} 
 N^{-n - \sum_{j} b(v_{j}^i)} \\ &\times \sum_{s_l,t_l\in S_n} \frac{1}{n!} \delta\left(\prod_{i,j_i} v_{j_i}^i \prod_{l=1}^G [s_l,t_l]\right) \ , \nonumber
\end{align}
where $l\in\{1,\cdots,G\}$ and $[s_l,t_l] = s_l t_l s_l^{-1} t_l^{-1}$.

\subsection{String theory interpretations} \label{sec:covering-maps}

For the following it will be important to understand the relation between the chiral partition function $Z^+_{\text{YM}}(G,0,N)$ and covering maps. Given $L$ elements $v_i \in S_n$ for a fixed $n$, it was shown in \cite{Gross:1993hu} that 
\begin{equation} \label{eq:gross-identity}
    \sum_{p_i \in [v_i]_n} \sum_{s_l,t_l\in S_n} \frac{1}{n!} \, \delta\left(p_1 \cdots p_L \prod_{l=1}^G s_l t_l s_l^{-1} t_l^{-1} \right) = \sum_{\Gamma \in H(g,G,B,L)} \frac{1}{|\text{Aut}(\Gamma)|} \ ,
\end{equation}
where $[v_i]_n$ is the conjugacy class of $v_i$ in $S_n$. Here $H(g,G,B,L)$ denotes the set of (potentially disconnected) covering maps of $\Sigma_T$ with genus $G$ for which the covering surface has genus $g$, and the total branching number is
\begin{equation}
    B = \sum_{j=1}^L b(v_j) \ ,
\end{equation}
where $L$ is the number of branch points. Here $b(v_j)=n-c(v_j)$ with $c(v_j)$ being the number of cycles in the cycle decomposition of $v_j$ (including trivial cycles), see the paragraph below eq.~(\ref{eq:omega-n}). Furthermore $\text{Aut}(\Gamma)$ is the group of automorphisms that leave the covering map $\Gamma$ invariant, see below.\footnote{In eq.~\eqref{eq:gross-identity} it is implicitly assumed that the branch points are distinct, see \cite{Gross:1993hu}.} Finally, we recall for later usage the Riemann-Hurwitz formula 
\begin{equation} \label{eq:riemann-hurwitz}
    2-2g = n(2-2G)-B \ .
\end{equation}

Let us briefly review how eq.~\eqref{eq:gross-identity} is obtained. Suppose $X$ is a connected manifold. Then there is a $1$-$1$ correspondence between the set of unbranched $n$-sheeted covering maps of $X$, and the set of equivalence classes of homomorphisms $\rho:\pi_1(X)\rightarrow S_n$, where equivalence is defined via conjugation by an element of $S_n$, see e.g.\ \cite{Hatcher:2002}. The identity in eq.~\eqref{eq:gross-identity} is obtained by applying this correspondence to $X=\Sigma_T-\{x_1,\cdots,x_L\}$ for $L$ distinct points on $\Sigma_T$, where the sum on the LHS counts each homomorphism with an equal weight $\frac{1}{n!}$. Associated to a covering map $\Gamma:\Sigma_W \rightarrow \Sigma_T$, there are several equivalent homomorphisms, and in fact, for any element $s\in S_n$, the homomorphism $s \rho s^{-1}$ is describing the same covering map using a different labelling of the sheets. However, given an automorphism of $\Gamma$, i.e.\ a smooth bijective map $f:\Sigma_W \rightarrow \Sigma_W$ such that $\Gamma \circ f = \Gamma$, the induced homomorphism $f_{\star}$ does not change $\rho$, i.e.\ $f_{\star} \rho f_{\star}^{-1}=\rho$. This shows that the sum on the LHS can be written as a sum over equivalence classes times $\frac{n!}{|\text{Aut}(\Gamma)|}$, which gives the RHS. Applying eq.~\eqref{eq:gross-identity} to the partition function in \eqref{eq:ym-g>1} for $G>1$ then leads to 
\begin{equation}
Z^+_{\text{YM}}(G,0,N) = \prod_{i=1}^{2G-2} \sum_{k_i=0}^{\infty} \sum_{\Gamma \in H(g,G,B,L=\sum_{i=1}^{2G-2} k_i)} \frac{1}{|\text{Aut}(\Gamma)|} (-1)^{\sum_{i=1}^{2G-2} k_i} N^{2-2g} \ .
\end{equation}
It is now straightforward to show that
\begin{equation} \label{eq:ym-exponential}
Z^+_{\text{YM}}(G,0,N) = \exp{\Bigg[ \sum_{g=0}^\infty \sum_{B=0}^{\infty} \sum_{L=0}^B {2-2G \choose L} \sum_{\Gamma \in H(g,G,B,L)_{\text{conn.}}} \frac{1}{|\text{Aut}(\Gamma)|} N^{2-2g} \Bigg]} \ ,
\end{equation}
where the sum is restricted to connected covering maps and 
\begin{equation}
    {2-2G \choose L} = (-1)^L \frac{(2G+L-3)!}{(2G-3)! L!} \ .
\end{equation}
This is in agreement with eq.~(5.23) of \cite{Cordes:1994sd}. Although we did not present the derivation, it is straightforward to see that eq.~\eqref{eq:ym-exponential} also holds for the cases $G=0,1$.

\subsection{2D YM correlation functions} \label{sec:ym-corr}
In the next sections, we will need to evaluate correlation functions in $2$D YM, and we therefore also review briefly how they can be calculated. The gauge-invariant observables of $2$D YM we shall consider are the Wilson loop operators \cite{Witten:1991we,Rajeev:1988zb}. They are associated to a loop $\gamma$ and act as a trace on the holonomy around the loop. The $h$-point function of such Wilson loop operators on $\Sigma_T$ is then defined to be \cite{Gross:1993yt}
\begin{equation} \label{eq:ym-with-holes}
    \left\langle \prod_{j=1}^h \mathcal{O}_{\gamma_j} \right\rangle =\prod_{j=1}^h  \int_{\text{SU}(N)}  \text{d}U_j \, Z^+_{\text{YM}}(G,\lambda A,N;h)(\{U_j\}_{j=1}^h) \, \prod_{j=1}^h \mathcal{O}_{\gamma_j}(U_j^{\dagger}) \ ,
\end{equation}
where $U_j$ is the holonomy around the $j$th loop, and $\mathcal{O}_{\gamma_j}(U_j^{\dagger})\in\mathbb{C}$ is the trace associated to ${\cal O}_{\gamma_j}$. Furthermore, 
\begin{equation} \label{eq:ym-holes}
  \begin{split}
      Z^+_{\text{YM}}&(G,\lambda A,N;h)(\{U_j\}_{j=1}^h) \\&= \sum_R (\dim R)^{2-2G-h} \exp{\Big[-\frac{\lambda A}{2 N} C_2(R)\Big]} \prod_{j=1}^h \chi_R(U_j) \ 
  \end{split}
\end{equation}
is the partition function of $2$D YM on $\Sigma_T$ for which $h\geq 0$ disks with boundaries given by the closed loops $\gamma_j$, $j=1,\ldots,h$ have been removed, and $U_j$ is the holonomy around the $j$th loop \cite{Migdal:1975zg,Rusakov:1990rs,Gross:1993yt}. 

We are primarily interested in the case $\lambda=0$, for which we can shrink the Wilson loop to a point. This is to say, we can define operators associated to a point via 
\begin{equation} \label{eq:state-operator-correspondence}
    \langle \mathcal{O}(x) \cdots \rangle = \lim_{\varepsilon\rightarrow 0^+}\int_{\text{SU}(N)} \text{d} U \, Z^+_{\text{YM}}(G,0,N;h+1)(\{U_j\}_{j=1}^h,U) \, \mathcal{O}_{\gamma_x}(U^\dagger) \ ,
\end{equation}
where $\cdots$ denotes the  other $h$ insertions, $\gamma_x = \partial D_{\varepsilon}(x)$ and $D_{\varepsilon}(x)$ is a disk around $x$.\footnote{As long as $D_{\varepsilon}$ has a vanishing area as $\varepsilon\to 0^+$, the RHS is independent of $\gamma_x$ even for $\lambda\neq 0$. For $\lambda=0$, the correlator is actually independent of $x$ as the theory is topological.}
Since the observables $\mathcal{O}_{\gamma}$ are traces, one natural basis is in terms of the characters of the irreducible representations. However, for the comparison to string theory, it was noted in \cite{Gross:1993yt} that the basis where the observables are parametrised by permutations $\sigma\in S_n$ is more convenient: if $\sigma$ is a permutation of $S_n$ with $f$ cycles of length $k_j\geq 1$, $j=1,\ldots,f$, then we define 
\begin{equation} \label{eq:upsilon-def}
    \Upsilon_\sigma(U) = \prod_{j=1}^f \tr{U^{k_j}} \ .
\end{equation}
Conversely, we can also express the characters of the irreducible representations in terms of the $\Upsilon_\sigma(U)$
\begin{equation}\label{2.19}
    \chi_{R_n}(U) = \sum_{\sigma\in S_n} \frac{1}{n!} \chi_{Y_{R_n}}(\sigma) \Upsilon_\sigma(U) \ ,
\end{equation}
where the Young diagram $Y_{R_n}$ associated to the representation $R_n$ has $n$ boxes. Finally, we can also express $\Upsilon_\sigma(U)$  as 
\begin{equation} \label{eq:inversion-formula}
    \Upsilon_\sigma(U) = \sum_{R_n} \chi_{Y_{R_n}}(\sigma) \chi_{R_n}(U) \ .
\end{equation}

\subsection{Symmetric orbifold theories} \label{sec:symm-review}
In this section, we briefly review symmetric orbifold theories and their grand canonical ensemble, see \cite{Dei:2019iym} for a good review. Given a $2$D CFT $M$ and an integer $n\geq 0$, we will denote the symmetric orbifold of $M$ as $\text{Sym}^n(M)=M^{\otimes n}/S_n$.\footnote{By definition, the theory for $n=0$ is trivial, i.e.\ it has only one state with vanishing conformal weight.} $M$ is called the seed theory. $\text{Sym}^n(M)$ is a CFT and its spectrum consists of an untwisted sector that comprises the $S_n$ invariant states of the tensor theory $M^{\otimes n}$. In addition, the theory contains twisted sector states that are associated to elements $v\in S_n$. Here a state in the $v$-twisted sector imposes the periodicity conditions on the fields in the tensor theory
\begin{equation}
    F^{(j)}(e^{2\pi i} x,e^{-2\pi i} \bar x) = F^{v(j)}(x,\bar x) \ , \quad v \in S_n \ , \quad j \in \{1,\cdots,n\} \ ,
\end{equation}
where $F^{(j)}$ is an arbitrary field in the $j$th copy of the seed theory. Actually, the orbifold action maps the twisted sectors associated to a fixed conjugacy class into one another, and it is therefore convenient to define the orbifold invariant operators via 
\begin{equation} \label{eq:twisted-ground-rescaled}
    \sigma_{[v]}(x) = \sum_{w\in[v]} \sigma_{w}(x) \ .
\end{equation}
In the following $\sigma_{[v]}(x)$ will usually denote the ground state of the corresponding twisted sector. 

The correlation functions of symmetric orbifolds are most easily discussed in the so-called grand canonical ensemble \cite{Eberhardt:2020bgq,Aharony:2024fid}. Suppose we are interested in the correlation functions of the symmetric orbifold on the Riemann surface $\Sigma_T$ of genus $G$. Then we consider the grand canonical ensemble, defined by 
\begin{equation} \label{eq:grand-def}
    \text{grand}_p(M) = \bigoplus_{n=0}^{\infty} \, p^n \, \text{Sym}^n(M) \ ,
\end{equation}
where the fugacity $p$ is set to be
\begin{equation}
    g_s^{2G-2} = p \ , \quad G\neq 1 \ ,
\end{equation}
and $g_s$ is a fixed parameter (the string coupling constant). The symmetric orbifold correlators then take the form \cite{Aharony:2024fid}
\begin{equation} \label{eq:grand-corr-formula}
    \left\langle \prod_{l=1}^L \sigma_{[v_l]}(x_l) \right\rangle_{\text{grand}(M)} = \sum_{\Gamma:\Sigma_W \to \Sigma_T} g_s^{2g-2} \, \frac{I_M(\Sigma_W)}{|\text{Aut}(\Gamma)|} \ ,
\end{equation}
where we have rescaled the operators as in \cite[eq.~(2.10)]{Benizri:2025xmz}, and we sum over all holomorphic covering maps (connected or not) $\Gamma:\Sigma_W\rightarrow \Sigma_T$ from Riemann surfaces $\Sigma_W$ of genus $g$ to $\Sigma_T$ that have $L$ branch points. Here $I_M(\Sigma_W)$ is the lift of the correlation function to the covering surface; if the operators $\sigma_{[v_l]}$ are twisted sector ground states, then this is just the vacuum correlator on the covering surface. In general, $I_M(\Sigma_W)$ is nevertheless non-trivial since it captures the conformal factor associated to the covering map $\Gamma$. Note that the genus of the covering map only enters via $g_s^{2g-2}$, and this is the reason why the grand canonical ensemble is particularly convenient --- in the canonical ensemble, i.e.\ for fixed $n$, the genus dependence is much more complicated, see \cite{Pakman:2009zz}.

\section{From the symmetric orbifold to 2D YM and back} \label{sec:qft-relation}

In the previous section, we introduced a TQFT: the (chiral) 2D YM at zero coupling. Below we will also discuss another TQFT, the `trivial' symmetric orbifold theory, i.e.\ the case where the seed theory has only one state with vanishing weight, see Section~\ref{sec:symm-to-ym}. The goal of this section is to show that these two theories can be related to each other by a deformation constructed from a local operator.

Both directions of this relation, connecting the symmetric orbifold to 2D Yang-Mills and vice versa, turn out to be examples of a more general type of deformation, by which one considers a local operator $\mathcal{D}$ and deforms the TQFT action by that operator coupled to the Ricci scalar $R$ on the base space -- a procedure we dub a `Ricci deformation.' Before explaining how this type of deformation relates the trivial symmetric orbifold CFT to chiral 2D YM theory, we will discuss it more generally, giving particular attention to the details of why this type of deformation defines a new TQFT.

\subsection{Ricci deformation of a TQFT} \label{sec:tqft-deformation}
Consider a $2$D TQFT $\mathcal{T}_0$ with Hilbert space $\mathcal{H}$ spanned by states $\ket{U}$ such that
\begin{equation}
  \int \text{d} U \ket{U}\bra{U} = \boldsymbol{1} \ ,
\end{equation}
where $\boldsymbol{1}$ is the identity operator in the Hilbert space of $\mathcal{T}_0$. This $2$D TQFT lives on a Riemann surface. In particular, $\mathcal{H}$ is the space associated with an oriented circle; the circle with the opposite orientation carries the dual space $\mathcal{H}^\star$. In this section, we will frequently denote a Riemann surface with genus $G$ and $h$ boundaries as $(G,h)$. We denote the partition function on $(G,h)$ as $Z_{(G,h)}(U_1,\cdots,U_h)$. Here the $U_j$ label the states that are inserted on the boundaries while $U_j^\dagger$ would denote a state inserted in $\mathcal{H}^\star$. More generally, one can consider correlation functions on $(G,h)$, and the observables of $\mathcal{T}_0$ are a subset of the operators $\mathcal{O}:\mathcal{H}\to \mathbb{C}$. The correlation functions of a number of such observables $\mathcal{O}_i$ with $i=1,\cdots,M$ are denoted as
\begin{equation}
  \langle \mathcal{O}_1 \cdots \mathcal{O}_M \rangle_{(G,h)}(U_1,\cdots,U_h) \ .
\end{equation}
The TQFT amplitudes just discussed must respect the following \textit{gluing conditions}:
\begin{enumerate}[label=(\arabic*)]
  \item As $\mathcal{T}_0$ is a topological field theory, given an initial state $\ket{U}$ on the cylinder, one expects that the final state is not changed. In other words, for any observable $\mathcal{O}$,
  \begin{equation}
    \int \text{d}U \mathcal{O}(U^\dagger) Z_{(0,2)}(U,V) = \mathcal{O}(V) \ .
  \end{equation}
  \item Given a Riemann surface $(G,h+2)$ and insertions $\mathcal{O}_i$ with $i=1,\cdots,M$, gluing two of the boundaries must reproduce the same amplitude on a Riemann surface with genus $G+1$ and $h$ boundaries, i.e.\
  \begin{equation}
    \begin{split}
        \int \text{d}U &\langle \mathcal{O}_1 \cdots \mathcal{O}_{M} \rangle_{(G,h+2)}(U_1,\cdots,U_{h};U^\dagger,U) \\&= \langle \mathcal{O}_1 \cdots \mathcal{O}_{M} \rangle_{(G+1,h)}(U_1,\cdots,U_{h}) \ .
    \end{split}
  \end{equation}
  \item Assume that we have two Riemann surfaces $(G_1,h_1+1)$ and $(G_2,h_2+1)$, with insertions $\mathcal{O}^{(1)}_i$ and $\mathcal{O}^{(2)}_k$, where $i=1,\cdots,M_1$ and $k=1,\cdots,M_2$, on each of these surfaces respectively. We must have that
  \begin{equation}
    \begin{split}
          &\int \text{d} U \langle \mathcal{O}^{(1)}_1 \cdots \mathcal{O}^{(1)}_{M_1} \rangle_{(G_1,h_1+1)}(U_1,\cdots,U_{h_1};U^\dagger) \\ & \hspace{10em}\times \langle \mathcal{O}^{(2)}_1 \cdots \mathcal{O}^{(2)}_{M_2} \rangle_{(G_2,h_2+1)}(V_1,\cdots,V_{h_2};U) \\&= \langle \mathcal{O}^{(1)}_1 \cdots \mathcal{O}^{(1)}_{M_1}\mathcal{O}^{(2)}_1 \cdots \mathcal{O}^{(2)}_{M_2} \rangle_{(G_1+G_2,h_1+h_2)}(U_1,\cdots,U_{h_1},V_{1},\cdots,V_{h_2}) \ .
    \end{split}
  \end{equation}
\end{enumerate}
Starting with $\mathcal{T}_0$ and an observable $\mathcal{D}$, we would like to \textit{deform} this theory in a topological manner, i.e.\ the deformed theory itself is a TQFT. The most natural topological invariant of a Riemann surface is the Euler characteristic. Given this, we will deform $\mathcal{T}_0$ by
\begin{equation}
  \frac{1}{4\pi} \int_{\Sigma_T} \text{d}^2 x \sqrt{h} \, R_{h} \, \mathcal{D} + \frac{1}{2\pi} \oint_{\partial \Sigma_T} \text{d}s \, K_{h} \, \mathcal{D} = \chi(\Sigma_T) \mathcal{D} \ ,
\end{equation}
where $\chi(\Sigma_T)$ is the Euler characteristic of $\Sigma_T$. In other words, we consider a new TQFT, which we denote as $\mathcal{T}^{\mathcal{D}}$, whose amplitudes are the ones of $\mathcal{T}_0$ deformed by $e^{\chi(\Sigma_T) \mathcal{D}}$. Here $K_h$ is the extrinsic curvature. More specifically, suppose that $\Sigma_T$ has $h$ boundaries and we wish to deform an $M$-point function. Since observables act on $\mathcal{H}$, inserting an operator amounts to removing a small disk and integrating over the Hilbert space, cf.~eq.~\eqref{eq:state-operator-correspondence}. The amplitude therefore is computed on the surface $(G,h+M)$ where $G$ is the genus of $\Sigma_T$. We then expand the exponential using the (formal) binomial identity,
\begin{equation} \label{eq:exp-expansion}
  e^{(2-2G-h-M) \mathcal{D}} = \sum_{L=0}^\infty {2-2G-h-M \choose L} \left( e^{\mathcal{D}}-\boldsymbol{1} \right)^L \ .
\end{equation}
We then \textit{define} 
\begin{align} \label{eq:tqft-deformed-amplitudes}
    &\langle \mathcal{O}_1 \cdots \mathcal{O}_M \rangle^{\mathcal{D}}_{(G,h)}(U_1,\cdots,U_h) \\ &= \sum_{L=0}^{\infty} {2-2G-h-M \choose L} \langle \left(e^{\mathcal{D}}-\boldsymbol{1}\right)_1 \cdots \left(e^{\mathcal{D}}-\boldsymbol{1}\right)_L \mathcal{O}_1 \cdots \mathcal{O}_M \rangle_{(G,h)}(U_1,\cdots,U_h) \ , \nonumber
\end{align}
where the RHS is evaluated in the undeformed theory.\footnote{For $2-2G-h-M<0$, \eqref{eq:exp-expansion} is defined algebraically as the expansion of $\left[1+t (e^{\mathcal{D}}-1)\right]^{2-2G-h-M}$ around $t=0$ evaluated at $t=1$, also see eq.~\eqref{eq:omega-inverse-formula} and \cite{Gross:1993yt,Cordes:1994sd}.\label{footnote-expansion}} In fact, using Vandermonde's identity,
\begin{equation}
  \begin{split}
      &{2-2(G_1+G_2)-(h_1+h_2)-(M_1+M_2) \choose L} \\&= \sum_{L_1=0}^L {2-2G_1-h_1-M_1-1 \choose L_1} {2-2G_2-h_2-M_2-1 \choose L-L_1} \ ,
  \end{split}
\end{equation}
it is straightforward to check that \eqref{eq:tqft-deformed-amplitudes} defines a new TQFT that is consistent with the gluing conditions mentioned above. Here $M_i$ is the number of $\mathcal{O}_i$ insertions on $(G_i,h_i+1)$. We note that we are assuming that the insertions of $\left(e^{\mathcal{D}}-\boldsymbol{1}\right)_i$ are at distinct points and thus, this argument does not rely on introducing additional contact terms. However, one can use the undeformed TQFT fusion algebra to rewrite $\left(e^{\mathcal{D}}-\boldsymbol{1}\right)_1 \cdots \left(e^{\mathcal{D}}-\boldsymbol{1}\right)_L$ as a new operator. 

We will now discuss how the trivial symmetric orbifold and topological $2$D YM can be related to one another by deformations of the form \eqref{eq:tqft-deformed-amplitudes}.

\subsection{From symmetric orbifold to 2D YM} \label{sec:symm-to-ym}
In Section~\ref{sec:symm-review} we reviewed how correlation functions of a symmetric orbifold theory are related to covering maps. Let us now consider the case where the seed theory $M$ is trivial: this means that $M$ consists of only one state with vanishing conformal weight. We will frequently refer to the resulting theory as the `trivial symmetric orbifold' and denote it as $\text{Sym}(\cdot)$. Equivalently, one can think of the trivial symmetric orbifold as the $2$D Dijkgraaf-Witten theory with gauge group $S_n$ \cite{Dijkgraaf:1989pz}, which is a $2$D TQFT.\footnote{In particular, this theory can be realised as a lattice gauge theory where the holonomies take values in $S_n$. Since the connection is flat, following \cite{Dijkgraaf:1989pz}, it can be shown that the partition function and correlation functions agree with simply setting $I_M(\Sigma_W)=1$ in \eqref{eq:grand-corr-formula}.} In this case, the partition function with no insertions in \eqref{eq:grand-corr-formula} gives
\begin{equation} \label{eq:sym-pt-function}
  Z_{\text{grand}(\cdot)} = \exp{\left[\sum_{g=0}^\infty g_s^{2g-2} \sum_{\Gamma:\Sigma_W \to \Sigma_T} \frac{1}{|\text{Aut}(\Gamma)|}\right]} \ ,
\end{equation}
where we have used that the theory on the covering space is trivial. We note that the sum is over (connected) \textit{unbranched} covering maps of $\Sigma_T$. \eqref{eq:sym-pt-function} resembles \eqref{eq:ym-exponential} in some respect, except that the partition function of chiral $2$D YM includes a sum over \textit{branched} covering maps. This may suggest that the chiral $2$D YM partition function can be written as a deformation of the trivial symmetric orbifold theory, where the deformation introduces additional branch points. We will now show that this is indeed the case by explicitly constructing a privileged operator in the symmetric orbifold and performing a Ricci deformation. This deformation is in fact equivalent to that considered by Benizri and Troost \cite{Benizri:2025xmz}.

We start with the grand canonical ensemble of the trivial symmetric orbifold, see \eqref{eq:grand-def}. In particular, we note that the theory is a sum over $S_n$ product orbifolds where for each $n$, the Hilbert space is finite-dimensional. Given this, we deform the trivial symmetric orbifold, see eq.~\eqref{eq:tqft-deformed-amplitudes}, by
\begin{equation} \label{eq:log-omega}
  \mathcal{D}_n = \log \widehat{\Omega}_n \ ,
\end{equation}
where $\widehat{\Omega}_n$ is defined as
\begin{equation}
  \widehat{\Omega}_ n = \sum_{v\in S_n} \sigma_{v}(x) \ ,
\end{equation}
see eq.~\eqref{eq:omega-n}, and in particular the discussion below \eqref{eq:grand-corr-formula} about the normalisation of the twist fields $\sigma_v(x)$. We now want to show that the deformed partition function on a Riemann surface of genus $G$ is equal to the chiral 2D YM partition function:
\begin{equation} \label{eq:ym-from-sym}
  Z^+_{\text{YM}}(G,0,N) = \Braket{ \exp{\left(\frac{1}{4\pi}\int \text{d}^2 x \, \sqrt{h} \, R_h \, \mathcal{D}(x)\right)}} \ ,
\end{equation}
where the RHS is computed in the trivial symmetric orbifold. In order to compute this, we use \eqref{eq:exp-expansion} to write
\begin{equation}
  e^{(2-2G) \mathcal{D}_n} = \sum_{L=0}^{\infty} {2-2G \choose L} \left( \widehat{\Omega}_n-\boldsymbol{1}\right)^L \ ,
\end{equation}
see \eqref{eq:log-omega}. Next we employ the general formula 
\begin{equation} \label{eq:symm-to-ym-eq1}
  \begin{split}
      \langle \sigma_{[v_1]}(x_1) &\cdots \sigma_{[v_L]}(x_L) \rangle \\&= \sum_{n=0}^{\infty} \sum_{p_i \in [v_i]_n} \sum_{s_l,t_l\in S_n} \frac{g_s^{B-n(2-2G)}}{n!} \, \delta\left(p_1 \cdots p_L \prod_{l=1}^G s_l t_l s_l^{-1} t_l^{-1} \right) \ ,
  \end{split}
\end{equation}
where $B=\sum_{j=1}^{L} b(v_j)$, i.e.\ the sum of branching numbers, and $g_s=1/N$, see eqs.~\eqref{eq:grand-corr-formula-app-1} and \eqref{eq:grand-corr-formula-app-1-1}. Summing over $[v_j]\neq \{1\}$ in the RHS of \eqref{eq:symm-to-ym-eq1}, we have
\begin{equation}
  \begin{split}
      \big\langle (\widehat{\Omega}-\boldsymbol{1})(x_1) &\cdots (\widehat{\Omega}-\boldsymbol{1})(x_L) \big\rangle \\&= \sum_{n=0}^{\infty} \sum_{s_l,t_l\in S_n} \frac{g_s^{-n(2-2G)}}{n!} \, \delta\left((\Omega_n-\boldsymbol{1})^L \prod_{l=1}^G s_l t_l s_l^{-1} t_l^{-1} \right) \ ,
  \end{split}
\end{equation}
and after performing the sum over $L$ we eventually get
\begin{equation}
    \langle \widehat{\Omega}^{2-2G} \rangle = \sum_{n=0}^{\infty} \sum_{s_l,t_l\in S_n} \frac{g_s^{-n(2-2G)}}{n!} \, \delta\left(\Omega_n^{2-2G} \prod_{l=1}^G s_l t_l s_l^{-1} t_l^{-1} \right) \ ,
\end{equation}
which verifies \eqref{eq:ym-from-sym}, see eq.~\eqref{eq:delta-ym}.

\subsection[\texorpdfstring{From $2$D YM to symmetric orbifolds}{From 2D YM to symmetric orbifolds}]{\boldmath \texorpdfstring{From $2$D YM to symmetric orbifolds}{From 2D YM to symmetric orbifolds}} \label{sec:ym-to-symm}
In the previous section, we have shown that the topological chiral $2$D YM partition function can be obtained as a deformation of the trivial symmetric orbifold. If these two theories indeed lie on the same moduli space, it should then also be possible to deform $2$D YM and recover the trivial symmetric orbifold. This is the topic of the next three sections.

In Section~\ref{sec:ym-corr} we reviewed the observables of $2$D YM and how their correlation functions can be calculated. We now want to find an operator $\mathcal{D}$ which, when promoted to a Ricci deformation as discussed in Section \ref{sec:tqft-deformation}, relates the partition function of free chiral 2D YM to the partition function of the trivial symmetric orbifold. The latter has the form, 
\begin{equation} \label{eq:trivial-symm-section-3}
    Z_{\text{grand}(\cdot)} = \sum_{n=0}^\infty \sum_{R_n} \left(\frac{g_s^{-n}}{n!} \dim Y_{R_n}\right)^{2-2G} \ ,
\end{equation}
as follows from the analysis in Appendix~\ref{app:delta}, eq.~\eqref{eq:trivial-symm-corr-formula-app} with $h=0$, see also \cite{Dijkgraaf:1989pz}.
Recall that a local operator $\mathcal{D}$ in 2D YM has an associated wavefunction $\mathcal{D}(U)$ depending on the $\text{SU}(N)$ holonomy around a small circle. We will construct $\mathcal{D}$ by specifying its wavefunction. First, we define an operator $X$ as a formal power series in $1/g_s$
\begin{equation}\label{eq:x-wavefunction}
X(U)=\sum_{\ell=1}^{\infty}\frac{\text{Tr}[U]^\ell}{g_s^{\ell}\ell!}\ .
\end{equation}
We then define\footnote{Note that the identity operator $\boldsymbol{1}$ has wavefunction $\boldsymbol{1}(U)=\delta(U)$, and so should not be replaced with the number $1$ when manipulating wavefunctions. In particular, $(\boldsymbol{1}+X)(U)$ is not the exponential $e^{g_s^{-1}\text{Tr}[U]}$, but rather $(\boldsymbol{1}+X)(U)=\delta(U)-1+e^{g_s^{-1}\text{Tr}[U]}$.}
\begin{equation}\label{eq:o-def}
\mathcal{D}=\log(\boldsymbol{1}+X)\ .
\end{equation}
We will now show that this operator defines the correct Ricci deformation.

First, we use \eqref{eq:exp-expansion} and write
\begin{equation} \label{eq:ym-1}
    \langle e^{(2-2G)\mathcal{D}} \rangle  = \sum_{L=0}^{\infty} {2-2G \choose L} \left\langle (e^{\mathcal{D}}-\boldsymbol{1})^L \right\rangle = \sum_{L=0}^{\infty}\binom{2-2G}{L}\Braket{X^L} \ .
\end{equation}
We can compute the expectation value $\Braket{X^L}$ using the general correlator formula \eqref{eq:ym-with-holes} and the power series \eqref{eq:x-wavefunction}. It will be useful to note the identity
\begin{equation} \label{eq:tru-dimyn-id}
    [\text{Tr}(U^\dagger)]^n = \sum_{R_n} (\dim Y_{R_n}) \chi_{R_n} (U^\dagger) \ ,
\end{equation}
see eqs.~\eqref{eq:upsilon-def} and \eqref{eq:inversion-formula}. Inserting this into a correlation function yields
\begin{align} \label{eq:ym-step-pp}
    \langle \text{Tr}[U_1]^{n_1} &\cdots \text{Tr}[U_{L}]^{n_L} \rangle \\&= \sum_{R} (\dim R)^{2-2G-L} \int_{\text{SU}(N)} \prod_{j=1}^{L} \text{d}U_j \, \chi_{R}(U_j) \, \sum_{R_{n_j}} (\dim Y_{R_{n_j}}) \chi_{R_{n_j}} (U^\dagger_j) \ . \nonumber
\end{align}
Performing the integral over the $U_j$ gives $\delta_{R,R_{n_j}}$. Therefore, the correlation function is only non-zero if all $n_j$ are equal, i.e.\ $n_j=n$ for $j=1,\cdots,L$ and an integer $n\geq 0$. In this case and using \eqref{eq:ym-step-pp}, we get
\begin{equation}
    \langle \text{Tr}[U]^n \cdots \text{Tr}[U]^n \rangle = \sum_{R_n} (\dim R_n)^{2-2G-L} (\dim Y_{R_n})^L \ .
\end{equation}
Substituting this back into \eqref{eq:ym-1} we get
\begin{equation}
    \langle e^{(2-2G)\mathcal{D}} \rangle = \langle \boldsymbol{1} \rangle + \sum_{n=1}^{\infty} \sum_{L=1}^\infty \sum_{R_n} {2-2G \choose L} \frac{g_s^{-nL}}{(n!)^L} (\dim R_n)^{2-2G-L} (\dim Y_{R_n})^L \ .
\end{equation}
Performing the sum over $L$ implies (see footnote~\ref{footnote-expansion})
\begin{equation} \label{eq:deformed-ym-final-pt-fn}
    \langle e^{(2-2G)\mathcal{D}} \rangle = 1+\sum_{n=1}^{\infty} \sum_{R_n} \left(\dim R_n + \frac{g_s^{-n}}{n!} \dim Y_{R_n}\right)^{2-2G} \ .
\end{equation}
Comparing this with the trivial symmetric orbifold partition function in eq.~\eqref{eq:trivial-symm-section-3}, and the topological chiral $2$D YM partition function in eq.~\eqref{eq:pt-fn-formula} with $\lambda=0$, we see that the deformation \eqref{eq:o-def} seems to interpolate between these two. In fact, if one could introduce an additional chemical potential that counts the number of boxes in $2$D YM, so that the deformed partition function becomes 
\begin{equation} \label{eq:deformed-ym-final-pt-fn-with-q}
    1+\sum_{n=1}^{\infty}\sum_{R_n} \left(q^{n} \dim R_n+\frac{ g_s^{-n}}{n!}\dim Y_{R_n}\right)^{2-2G} \ ,
\end{equation}
then the trivial symmetric orbifold partition functions would correspond to $q \to 0$ while keeping $g_s$ fixed. We will discuss in Section~\ref{sec:theta-angle} how one can obtain such a chemical potential, but first we want to generalise the present discussion to correlators.

\subsection{Correlation functions} \label{sec:ym-and-symm-corr}
Next we want to discuss how correlation functions can be related to one another. More specifically, we want to explain how the trivial symmetric orbifold correlators can be obtained from the perturbed 2D YM theory, where we switch on the deformation of eq.~\eqref{eq:o-def}. As before, this will lead to the analogue of eq.~(\ref{eq:deformed-ym-final-pt-fn}), see eq.~(\ref{eq:deformed-ym-corr}); the further modification that allows us to switch on a suitable chemical potential (see eq.~(\ref{eq:deformed-ym-corr-with-q})) will be discussed in Section~\ref{sec:theta-angle}. 

The first question we need to answer is how to identify operators between the two descriptions. As we have mentioned before, there is a natural class of operators in 2D YM that are associated to permutations in $S_n$, see the discussion around eq.~(\ref{eq:upsilon-def}). It is tempting to identify these operators with the twisted sector ground states in the symmetric orbifold, and except for two minor modifications, this will turn out to be correct. First of all, the symmetric orbifold operators only depend on the conjugacy classes, so we should sum over all representatives in a given conjugacy class. Secondly, the calculation of the symmetric orbifold correlators is most conveniently described in the grand canonical ensemble, and thus we need to embed a given permutation into the grand canonical setup. The most natural way of doing so is  by adjoining sufficiently many trivial cycles to the cycle shape defining the permutation. We thus propose that the 2D YM counterpart of the grand-canonical $[v]$-twisted sector operator is\footnote{The definition of $\Upsilon_{[v]}(U)$ is reminiscent of the notion of a partial permutation in the grand canonical ensemble of $S_n$ gauge theories \cite{Benizri:2024mpx,Benizri:2025bok}. In \cite{Benizri:2025xmz}, the authors proposed a similar duality between partial permutations and wavefunctions in 2D YM, see their (5.12). It would be interesting to understand this relationship in more detail.}
\begin{equation} \label{eq:upsilon-cong-def}
    \Upsilon_{[v]}(U) = \sum_{n=0}^\infty \frac{g_s^{-c(v)}}{n!} \sum_{\sigma\in [v]_n \subset S_n}\Upsilon_{\sigma}(U) \ ,
\end{equation}
where $\Upsilon_\sigma(U)$ is defined in eq.~\eqref{eq:upsilon-def}, and $c(v)$ is the total number of cycles of $v$ inside $S_n$, including cycles of length $1$. Finally, $[v]_n$ is the conjugacy class of $v\in S_n$ where the different incarnations (for different values of $n$) only differ by trivial cycles, and we work with the convention that $[v]_n \subset S_n$ is empty if $v$ does not `fit' into $S_n$, i.e.\ if the combined length of the non-trivial cycles is bigger than $n$. 

The correlation functions of the observables of eq.~\eqref{eq:upsilon-cong-def} can now be straightforwardly calculated, see Appendix~\ref{app:A.2}, and we find 
\begin{equation} \label{eq:upsilon-cong-corr}
    \begin{split}
        \left\langle \prod_{j=1}^{h} \Upsilon_{[v_j]} \right\rangle &= \sum_{n=0}^\infty \frac{g_s^{-\sum_{j=1}^{h}c(v_j)}}{(n!)^h} \sum_{R_n} (\dim R_n)^{2-2G-h} \prod_{j=1}^{h} |[v_j]_n| \chi_{Y_{R_n}}(v_j) \ ,
    \end{split}
\end{equation}
where $|[v_j]_n|$ denotes the size of the conjugacy class $[v_j]_n$ regarded as a conjugacy class inside $S_n$. 

Next, we need to \textit{deform} the correlation function \eqref{eq:upsilon-cong-corr} using the deformation operator $\mathcal{D}$ defined in eq.~\eqref{eq:o-def}. Thus we need to generalise the correlator to include also $f$ additional insertions. This can also be calculated by similar methods, see again Appendix~\ref{app:A.2}, and the answer can be written as 
\begin{equation} \label{eq:branched-yang-mills-correlator}
    \left\langle \prod_{j=1}^{h} \Upsilon_{[v_j]} \prod_{j=1}^{f} \mathcal{O}_j \right\rangle = \int_{\text{SU}(N)} \prod_{j=1}^{f} \text{d} U_j Z^+_{G,[v_1],\ldots,[v_h]}(U_1,\ldots,U_{f}) \prod_{j=1}^{f}\mathcal{O}_j(U_j^\dagger) \ ,
\end{equation}
where
\begin{equation}\label{eq:upsilon-cong-corr-general}
 \begin{split}
 &Z^+_{G,[v_1],\ldots, [v_h]}(U_1,\ldots,U_{f})\\
  &=\sum_{n=0}^\infty \frac{g_s^{-\sum_{j=1}^{h}c(v_j)}}{(n!)^{h}} \sum_{R_n}(\dim R_n)^{2-2G-h-f}\prod_{j=1}^{h}|[v_j]_n|\chi_{Y_{R_n}}(v_j)\prod_{j=1}^{f}\chi_{R_n}(U_j) \ .
 \end{split}
\end{equation}
With these preparations we can then determine the perturbed correlator, i.e.\
\begin{equation} \label{eq:corr-ym-to-symm-main}
I_{[v_1],\ldots,[v_h]}=\Braket{\prod_{j=1}^{h} \Upsilon_{[v_j]}(y_j) \, \exp\left[(2-2G-h)\mathcal{D}\right]} \ ,
\end{equation}
see eq.~\eqref{eq:o-def}, and perform the perturbative expansion. The computation is almost identical to the previous section: one uses eqs.~\eqref{eq:exp-expansion} and \eqref{eq:tru-dimyn-id} to expand \eqref{eq:corr-ym-to-symm-main}. Upon taking the integrals over the different $\text{SU}(N)$ elements, see $\chi_{R_n}(U_j)$ in \eqref{eq:upsilon-cong-corr-general}, only correlation functions of equal powers of $\tr{U_j}$ are non-zero. Using this, one can eventually resum the deformed correlator as\footnote{Here we assume that at least one of the $v_j$ is not equal to the identity, so that the $n=0$ term in the RHS of eqs.~\eqref{eq:deformed-ym-corr} and \eqref{eq:deformed-ym-corr-with-q} vanishes. Otherwise, the $n=0$ term must be replaced with $1$, see eqs.~\eqref{eq:deformed-ym-final-pt-fn} and \eqref{eq:deformed-ym-corr-with-q}.}
\begin{align} \label{eq:deformed-ym-corr}
        &I_{[v_1],\ldots,[v_h]} \\&= \sum_{n=0}^\infty \sum_{R_{n}}\frac{g_s^{-\sum_{j=1}^{h}c(v_j)}}{(n!)^{h}} \left(\dim R_{n}+\frac{g_s^{-n}}{n!}\dim Y_{R_n}\right)^{2-2G-h}\prod_{j=1}^{h}|[v_j]_n|\chi_{Y_{R_{n}}}(v_j) \ . \nonumber
\end{align}
As for the case of the partition function, introducing an additional chemical potential that counts the number of boxes in $2$D YM then leads to 
\begin{equation} \label{eq:deformed-ym-corr-with-q}
    \begin{split}
        \sum_{n=0}^\infty \sum_{R_{n}}&\frac{g_s^{-\sum_{j=1}^{h}c(v_j)}}{(n!)^{h}} \\ &\times \left(q^{n}\dim R_{n}+\frac{g_s^{-n}}{n!}\dim Y_{R_n}\right)^{2-2G-h}\prod_{j=1}^{h}|[v_j]_n|\chi_{Y_{R_{n}}}(v_j) \ .
    \end{split}
\end{equation}

\subsection{Chemical potential} \label{sec:theta-angle}

Finally, we want to address the question of how one can introduce a chemical potential that counts the number of boxes in chiral $2$D YM theory. We begin by considering the BF formulation of $2$D YM as
\begin{equation} \label{eq:BF}
    S_{\text{BF}} = -i \int_{\Sigma_T} \tr{B \wedge F} + \frac{g_{\text{YM}}^2}{2} \int_{\Sigma_T} \text{d}^2 x \sqrt{h} \, \tr{B^2} \ .
\end{equation}
Here $B$ is a $0$-form on $\Sigma_T$, while $F$ is the field strength of the gauge field $\mathcal{A}$. In fact, upon integrating $B$ out, this action is equivalent to \eqref{eq:ym-action} \cite{Witten:1991we}. As is clear from eq.~\eqref{eq:deformed-ym-corr-with-q} as well as the definition of the correlators in \eqref{eq:ym-with-holes}, we are looking for a deformation for which 
\begin{equation}\label{aim}
    \sum_{n=0}^\infty \sum_{R_n} \left(\cdots (\dim R_n)^{2-2G-h} \cdots\right) \mapsto \sum_{n=0}^\infty \sum_{R_n} \left(\cdots (q^{n} \dim R_n)^{2-2G-h} \cdots\right) \ .
\end{equation}
In fact, since the only change from chiral $2$D YM to \eqref{aim} is the replacement $\dim R_n \mapsto q^n \dim R_n$, it is straightforward to see that applying the deformations discussed in Sections~\ref{sec:tqft-deformation}, \ref{sec:ym-to-symm} and \ref{sec:ym-and-symm-corr} to the TQFT defined by \eqref{aim} indeed reproduces eqs.~\eqref{eq:deformed-ym-final-pt-fn-with-q} and \eqref{eq:deformed-ym-corr-with-q}. Coming back to identifying the deformation that reproduces \eqref{aim}, the deformation should depend on the Euler characteristic of the target space. This suggests the ansatz
\begin{equation}\label{deform}
    \delta S_{\text{BF}} = -\frac{\theta}{4\pi} \int_{\Sigma_T} \text{d}^2 x \sqrt{h} \, R_h \tr{B} -\frac{\theta}{2\pi} \int_{\partial \Sigma_T} \text{d} s  \, K_h \tr{B} \ ,
\end{equation}
where $K_h$ is the extrinsic curvature. Note that this term is non-zero if the gauge group is $\text{U}(N)$ --- it vanishes for $\text{SU}(N)$.  In this case, the partition function of the deformed theory on a Riemann surface with $h$ boundaries can be computed, e.g.\ using the techniques studied in \cite{Blau:1993tv,Blau:1993hj}. This derivation is discussed in more detail in Appendix~\ref{app:theta}, and the final result is
\begin{equation} \label{eq:pt-fn-formula-un}
    \begin{split}
        &Z^{\text{U}(N)}_{\text{YM}}(G,\lambda A,N;h)(\{U_j\}_{j=1}^h) \\ &=\sum_R(q^{C_1(R)} \dim R)^{2-2G-h} \exp{\Big[-\frac{\lambda A}{2 N} C_2(R) \Big]} \prod_{j=1}^{h} \chi_R(U_j) \ , \quad q=\exp{\theta} \ ,
    \end{split}
\end{equation}
where the sum is over all irreducible representations of $\text{U}(N)$, and $C_1(R)$ and $C_2(R)$ are the first and second Casimirs of $\text{U}(N)$, respectively. One can label the irreducible representations of $\text{U}(N)$ in terms of pairs of Young diagrams $(\Lambda;\bar \Lambda)$ that label the boxes and anti-boxes, respectively,  see e.g.~\cite{Candu:2012jq}. Then 
\begin{equation}
    C_1(R) = |\Lambda|-|\bar \Lambda| \ ,
\end{equation}
where $|\cdot|$ denotes the number of boxes in the corresponding Young diagram. Restricting to chiral YM theory means that we are only considering $\text{U}(N)$ representations with $\bar\Lambda=0$, and thus $C_1(R)=n$, the number of boxes in $\Lambda$. Then  the deformation eq.~(\ref{deform}) has indeed the desired effect, cf.\ eqs.~(\ref{aim}) and (\ref{eq:pt-fn-formula-un}).

\section{The worldsheet theory} \label{sec:worldsheet}

As both the trivial symmetric orbifold and free 2D Yang-Mills theory are topological field theories, the string dual we construct will fittingly be a topological string theory. As we shall see, we can obtain this topological string theory from a tensionless AdS$_3$ worldsheet description, see Section~\ref{sec:holographic}.\footnote{As we shall see, this description is `even more tensionless' than that of \cite{Eberhardt:2019ywk,Eberhardt:2020akk} in that we take the (bosonic) level of the $\mathfrak{sl}(2,\mathbb{R})$ algebra to zero.} However, the resulting theory can also be described as a more standard topological A-model with target space $\Sigma_T$, and we shall first explain it in this language, see Section~\ref{sec:topological-string}. The relation between the two descriptions is that, in the three-dimensional description, the strings are glued to the $\text{AdS}_3$ boundary, and so the sigma model has an effectively two-dimensional target space.

\subsection{The topological string and the infinite-volume limit} \label{sec:topological-string}

The first and most direct construction of our worldsheet theory is as a topological A-model on the surface $\Sigma_T$. Since $\Sigma_T$ is generically not Calabi-Yau, defining a topological string theory on it requires some care. We follow the approach of \cite{Frenkel:2005ku}, which defines a topological string on a generic complex manifold $X$ by taking an appropriate `infinite-volume' limit of an ordinary topological sigma model on $X$. 

Let us briefly review the general setup of \cite{Frenkel:2005ku}. The fundamental fields on the worldsheet are:
\begin{itemize}

    \item Complex coordinate fields $x^{i}$ and $x^{\bar\imath}$.

    \item One-forms with cotangent space-time indices: $\beta_{i}$ (worldsheet weight $(1,0)$) and $\bar{\beta}_{\bar\imath}$ (worldsheet weight $(0,1)$).

    \item Fermionic worldsheet scalars carrying space-time vector indices: $\theta^{i}$ and $\bar{\theta}^{\bar\imath}$.

    \item Fermionic one-forms with cotangent space-time indices: $p_{i}$ (worldsheet weight $(1,0)$) and $\bar{p}_{\bar\imath}$ (worldsheet weight $(0,1)$).
    
\end{itemize}
In order to define a topological sigma model, we must also introduce a Hermitian metric $g_{i\bar\jmath}$ on $X$. The action is
\begin{equation}\label{eq:topological-action-main}
S_X=\frac{1}{2\pi}\int_{\Sigma}\left(\beta_i\overline{\partial}x^i+\bar\beta_{\bar\imath}\partial x^{\bar\imath}+p_i\bar{D}\theta^i+\bar{p}_{\bar\imath}D\bar{\theta}^{\bar\imath}+R\indices{^i^{\bar\jmath}_k_{\bar\ell}}p_i\bar{p}_{\bar\jmath}\theta^k\bar{\theta}^{\bar\ell}-g^{i\bar\jmath}\beta_i\bar{\beta}_{\bar\jmath}\right)\ ,
\end{equation}
where the covariant derivatives are given by the pullback of the covariant derivative on $X$ by $x$, namely
\begin{equation}
\begin{split}
\bar{D}\theta^i&=\overline{\partial}\theta^i+\overline{\partial}x^j\Gamma\indices{^i_j_k}\theta^k\ ,\\
D\bar\theta^{\bar\imath}&=\partial\bar\theta^{\bar\imath}+\partial x^{\bar\jmath}\Gamma\indices{^{\bar\imath}_{\bar\jmath}_{\bar k}}\bar\theta^{\bar k}\ .
\end{split}
\end{equation}
The action \eqref{eq:topological-action-main} is completely equivalent to the more familiar `second-order' action \cite{Witten:1988xj}, which can be seen by integrating out the Lagrange multipliers $\beta_i$ and $\bar\beta_{\bar\imath}$:
\begin{equation}
S_X\xrightarrow{\text{integrate out }\beta}\frac{1}{2\pi}\int_{\Sigma}\left(g_{i\bar\jmath}\,\overline{\partial}x^i\partial x^{\bar\jmath}+p_i\bar{D}\theta^i+\bar{p}_{\bar\imath}D\bar{\theta}^{\bar\imath}+R\indices{^i^{\bar\jmath}_k_{\bar\ell}}p_i\bar{p}_{\bar\jmath}\theta^k\bar{\theta}^{\bar\ell}\right)\ .
\end{equation}

In order to quantise this sigma model as a topological string, we require it to be a $c=0$ conformal field theory with twisted $\mathcal{N}=(2,2)$ supersymmetry. While this is certainly satisfied at the classical level, there is a conformal anomaly proportional to the Ricci tensor $R_{i\bar\jmath}$ on the target space \cite{Losev:2005pu,Frenkel:2005ku}. Thus, at the quantum level, conformal invariance of this model demands that the Ricci tensor vanishes ($R_{i\bar\jmath}=0$). Typically, this is taken as a topological restriction on the types of manifolds one can study (e.g. they must satisfy the Calabi-Yau condition $c_1(X)=0$). The insight of \cite{Frenkel:2005ku} is that, upon working in the first-order formalism, we can take a limit of the sigma model which is conformal even if $c_1(X)\neq 0$. To this end we rescale the metric by some constant $g\to tg$, which rescales $R\indices{^i^{\bar\jmath}_k_{\bar\ell}}\to t^{-1}R\indices{^i^{\bar\jmath}_k_{\bar\ell}}$. Taking $t\to\infty$ then yields a target space with infinite volume. Since both $R\indices{^i^{\bar\jmath}_k_{\bar\ell}}$ and $g^{i\bar{j}}$ scale as $t^{-1}$, the last two terms in the action \eqref{eq:topological-action-main} vanish and we are left with
\begin{equation}
S_X\xrightarrow{t\to\infty}\frac{1}{2\pi}\int_{\Sigma}\left(\beta_i\overline{\partial}x^i+\bar\beta_{\bar\imath}\partial x^{\bar\imath}+p_i\bar{D}\theta^i+\bar{p}_{\bar\imath}D\bar{\theta}^{\bar\imath}\right)\ .
\end{equation}
This model is conformal and is invariant under the $\mathcal{N}=(2,2)$ supersymmetry generated by the currents
\begin{equation}
G^-=-p_i\partial x^i\ ,\quad G^+=\beta_i\theta^i\ .
\end{equation}
The central charge vanishes by construction, since the bosonic and fermionic degrees of freedom carry the same quantum numbers.

In our particular case, the target is some Riemann surface $\Sigma_T$, which is not Calabi-Yau unless $G=1$. In this case, we have one complex coordinate $(\gamma,\bar\gamma)$, and we can simplify notation in the obvious way by defining $\theta=\theta^{\gamma}$, $\bar\theta=\bar\theta^{\bar\gamma}$, and dropping superfluous (co-)tangent indices. The resulting action is
\begin{equation}
S_{\Sigma_T}=\frac{1}{2\pi}\int_{\Sigma}(\beta\overline{\partial}\gamma+\bar\beta\partial\bar\gamma+p\bar{D}\theta+\bar{p}D\bar\theta)\ .
\end{equation}
Since we dropped the (co-)tangent indices, we have to be careful to remember that the fields $\beta$ and $p$ transform as holomorphic one-forms on $\Sigma_T$, while $\theta$ transforms like a holomorphic vector field on $\Sigma_T$. The twisted $\mathcal{N}=(2,2)$ algebra is generated by the combinations
\begin{equation}
G^-=-p\partial\gamma\ ,\quad G^+=\beta\theta\ .
\end{equation}

\paragraph{BRST quantisation:} Turning the topological sigma model with action $S_{\Sigma_T}$ into a bona fide topological string theory now follows by gauging the twisted $\mathcal{N}=(2,2)$ supersymmetry. In particular, if we introduce the BRST current and $b$-ghost
\begin{equation}
J_{\text{BRST}}=G^+\ ,\quad b=G^-\ ,
\end{equation}
then physical states on the worldsheet live in the cohomology of $Q_{\text{BRST}}=\oint J_{\text{BRST}}$, and correlation functions are defined by coupling $b=G^-$ to Beltrami differentials. We will revisit the computation of the worldsheet spectrum in Section \ref{sec:physical-states} and the computation of correlation functions in Section \ref{sec:checks}.

\subsection[A holographic realisation: AdS\texorpdfstring{$_3$}{3} at zero radius]{\boldmath A holographic realisation: AdS\texorpdfstring{$_3$}{3} at zero radius}\label{sec:holographic}

So far we have introduced a worldsheet theory based on a topological sigma model with target $\Sigma_T$ which we claim is dual to a specific topological field theory on $\Sigma_T$ (the trivial symmetric product orbifold). However, on general grounds, one would expect such a field theory to be dual to a three-dimensional bulk string theory by the AdS/CFT correspondence. 

What would such a bulk dual look like? We know that the central charge of the boundary theory vanishes by virtue of the theory being topological, and so the Brown-Henneaux formula would naively demand that
\begin{equation}\label{eq:brown-henneaux-main}
\frac{3\ell}{2G_3}=0\ ,
\end{equation}
where $G_3$ is the three-dimensional Newton constant and $\ell$ is the AdS radius. Since the boundary theory has a large number of degrees of freedom, we expect $G_3$ to be small, and so the only way for \eqref{eq:brown-henneaux-main} to be satisfied is for the AdS radius to be taken to vanish. At first glance this seems nonsensical, since the $\ell\to 0$ limit of $\text{AdS}_3$ is a singular space-time. However, in this section we will argue that not only is such a limit well-defined, but it is equivalent to the topological sigma model introduced in Section \ref{sec:topological-string}.

\paragraph{\boldmath The $\text{AdS}_3$ sigma model:} Our starting point is the sigma model for a \textit{bosonic} string propagating in $\text{AdS}_3$. In order for this to be a well-defined string background, it must be supported by $B$-field flux. The metric and $B$-field in the Poincar\'e coordinates are, in Euclidean signature,
\begin{equation}
\mathrm{d}s^2=\frac{\ell^2}{r^2}\left(\mathrm{d}r^2+\mathrm{d}\gamma\,\mathrm{d}\bar\gamma\right)\ ,\quad B=-\frac{\ell^2}{r^2}\mathrm{d}\gamma\wedge\mathrm{d}\bar\gamma\ .
\end{equation}
Here, $r$ is a radial coordinate and $\gamma,\bar\gamma$ are complex coordinates on the conformal boundary located at $r\to 0$. The worldsheet action on this background can be written in the form
\begin{equation}\label{eq:ads3-sigma-model}
\frac{\ell^2}{2\pi\alpha'}\int_{\Sigma}\left(\partial\Phi\,\overline{\partial}\Phi+r_0^{-2}e^{2\Phi}\partial\bar\gamma\,\bar\partial\gamma\right)\ ,
\end{equation}
where $e^{-\Phi}=r/r_0$ for some arbitrary reference scale $r_0$.

If we were to take the $\ell\to 0$ limit right away, we would be left with a trivial theory with vanishing action. However, we can pass to a first-order formalism by introducing Lagrange multipliers $\beta,\bar\beta$. After rescaling the scalar $\Phi$, we are left with the action
\begin{equation}\label{eq:wakimoto-action}
\frac{1}{2\pi}\int_{\Sigma}\left(\beta\overline{\partial}\gamma+\bar\beta\partial\bar\gamma+\frac{1}{2}\partial\Phi\,\overline{\partial}\Phi-\frac{Q}{4}R\Phi-\mu\beta\bar\beta\,e^{-Q\Phi}\right)\ .
\end{equation}
The linear dilaton term $QR\Phi$ is introduced by a careful consideration of the path integral measure \cite{Giveon:1998ns}, and the charge $Q$ is determined in terms of the AdS radius as
\begin{equation}
Q=\sqrt{\frac{2}{k-2}}\ ,\quad k=\frac{\ell^2}{\alpha'}\ .
\end{equation}
Furthermore, the interaction coefficient $\mu$ is dimensionful and proportional to $\alpha'r_0^2/\ell^2$. The action \eqref{eq:wakimoto-action} is precisely the action of the $\text{SL}(2,\mathbb{R})$ WZW model at level $k$ \cite{Giveon:1998ns,Maldacena:2000hw}. The central charge of the theory can be obtained by treating the interaction term perturbatively and computing the central charge of the free $\beta,\gamma$ system and the linear dilaton $\Phi$. The $\beta,\gamma$ system has central charge $2$, while $\Phi$ has central charge $1+3Q^2$, so that the full sigma model has central charge
\begin{equation}\label{eq:k-central-charge}
c=3+3Q^2=\frac{3k}{k-2}\ .
\end{equation}
Now, set $\alpha'=1$ and consider the limit
\begin{equation}\label{eq:l-zero-limit}
\ell\to 0\ ,\quad \mu=\frac{r_0^2}{\ell^2}\quad\text{fixed}\ .
\end{equation}
Physically, since $r_0$ defines the reference scale in the radial direction, this limit corresponds to taking the AdS radius to zero while zooming in to the conformal boundary. If we had applied this limit directly to the classical sigma model \eqref{eq:ads3-sigma-model}, the result would have been a field theory with no kinetic term for the radial field $\Phi$. The virtue of working in the first-order formalism is that $\Phi$ indeed acquires a kinetic term and can be treated as a dynamical field.

\paragraph{Accidental supersymmetry:} After taking the limit \eqref{eq:l-zero-limit}, the background charge of the scalar field $\Phi$ becomes imaginary. If we redefine $\phi= -i\Phi$ to absorb this imaginary factor, then the action becomes
\begin{equation}
S=\frac{1}{2\pi}\int_{\Sigma}\left(\beta\overline{\partial}\gamma+\bar\beta\partial\bar\gamma-\frac{1}{2}\partial\phi\,\overline{\partial}\phi+\frac{1}{4}R\phi-\mu\beta\bar\beta\,e^{\phi}\right)\ .
\end{equation}
Thus, in these new variables, the radial direction $\phi$ can be treated as a scalar with background charge $Q=1$ and a `wrong sign' kinetic term. Interestingly, $\phi$ has just the right properties to be `fermionised' into a first-order system of anticommuting chiral fields. Specifically, we break up $\phi=\varphi+\bar\varphi$ into left- and right-moving scalars and define
\begin{equation}
p=e^{-\varphi}\ ,\quad\theta=e^{\varphi}\ ,\quad\bar{p}=e^{-\bar\varphi}\ ,\quad\bar\theta=e^{\bar\varphi}\ .
\end{equation}
The fermions $p,\theta$ have worldsheet conformal weights $\Delta(p)=1$ and $\Delta(\theta)=0$, and the worldsheet action can be rewritten in terms of these fields as
\begin{equation}\label{eq:fermionised-ads3}
S=\frac{1}{2\pi}\int_{\Sigma}\left(\beta\overline{\partial}\gamma+\bar\beta\partial\bar\gamma+p\overline{\partial}\theta+\bar{p}\partial\bar\theta-\mu\beta\bar\beta\theta\bar\theta\right)\ .
\end{equation}
Since the field content is two identical first order systems $(\beta,\gamma)$ and $(p,\theta)$ with opposite statistics, this action defines a worldsheet CFT of central charge $c=0$, in line with the $k\to 0$ limit of \eqref{eq:k-central-charge}.

The most striking feature is that, despite starting with a purely bosonic sigma model, the resulting conformal field theory has an accidental twisted $\mathcal{N}=(2,2)$ supersymmetry generated by the currents
\begin{equation}
G^+=\beta\theta\ ,\quad G^-=-p\partial\gamma\ ,\quad \bar{G}^+=\bar\beta\bar\theta\ ,\quad\bar{G}^-=-\bar{p}\overline{\partial}\bar\gamma\ .
\end{equation}
Thus, despite not defining a critical string theory as a bosonic string, the $\ell\to 0$ limit has the correct structure to be quantised as a \textit{topological string}! Specifically, we define $G^+$ and $\bar{G}^+$ to be the left- and right-moving BRST currents and the quantisation of the theory follows as usual. One nice feature of this choice of quantisation is that the interaction term in \eqref{eq:fermionised-ads3} is BRST-exact. Indeed,
\begin{equation}
\int_{\Sigma}\beta\bar\beta\theta\bar\theta=\frac{1}{2}\left\{Q_{\text{BRST}}+\overline{Q}_{\text{BRST}},\int_{\Sigma}(p\bar\beta\theta\bar\theta+\beta\bar{p}\theta\bar\theta)\right\}\ .
\end{equation}
Thus, the interaction term has no effect on the values of any physical (BRST-invariant) observables, and thus can be dropped, leaving us with the free theory
\begin{equation}\label{eq:ads3-free-fields}
S=\frac{1}{2\pi}\int_{\Sigma}\left(\beta\overline{\partial}\gamma+\bar\beta\partial\bar\gamma+p\overline{\partial}\theta+\bar{p}\partial\bar\theta\right)\ .
\end{equation}
The free fields satisfy the OPEs
\begin{equation}
\beta(z)\gamma(w)=-\frac{1}{z-w}\ ,\quad p(z)\theta(w)\sim\frac{1}{z-w}\ ,
\end{equation}
and their stress tensor is 
\begin{equation}
T=-\beta\partial\gamma-p\partial\theta\ .
\end{equation}

\paragraph{\boldmath As a WZW model:} As mentioned above, \eqref{eq:wakimoto-action} is the action for the $\text{SL}(2,\mathbb{R})$ WZW model at level $k$. Accordingly, the first-order action \eqref{eq:fermionised-ads3} should be related to the WZW model at level $k=0$. To make this precise, note that the currents
\begin{equation}
J^+=\beta\ ,\quad J^3=\beta\gamma+p\theta\ ,\quad J^-=\beta(\gamma^2)+2\gamma (p\theta)
\end{equation}
satisfy the OPEs
\begin{equation}
J^+(z)J^-(w)\sim-\frac{2J^3(w)}{z-w}\ ,\quad J^3(z)J^{\pm}(w)\sim\pm\frac{J^{\pm}(w)}{z-w}\ .
\end{equation}
In terms of modes, the currents satisfy the algebra
\begin{equation}
[J^+_m,J^-_n]=-2J^3_{m+n}\ ,\quad[J^3_m,J^{\pm}_{n}]=\pm J^{\pm}_{m+n}\ ,
\end{equation}
which is exactly the affine algebra $\mathfrak{sl}(2,\mathbb{R})_k$ at level $k=0$, i.e. the loop algebra of $\mathfrak{sl}(2,\mathbb{R})$.

\paragraph{Relation to the A-model:} At the moment, the relationship between the $\ell\to 0$ limit of the $\text{AdS}_3$ sigma model and the topological A-model introduced in Section \ref{sec:topological-string} is mostly structural: both theories have two first-order systems of opposite statistics. However, the A-model is defined with respect to a given Riemann surface $\Sigma_T$, while the $\text{AdS}_3$ sigma model makes no such reference. To bridge the gap, we need to understand how to modify our $\text{AdS}_3$ sigma model in such a way that the boundary can be an arbitrary Riemann surface.

To this end, recall that, in the Wakimoto representation, $\gamma$ is a worldsheet field parametrising a local coordinate on the $\text{AdS}_3$ boundary. If the boundary is a Riemann surface $\Sigma_T$, we can imagine covering it with multiple coordinate charts. The transition functions on the overlaps of these charts are holomorphic functions $\gamma'=f(\gamma)$. Thus, to understand how our worldsheet fields $\gamma,\beta,\theta,p$ behave on a surface $\Sigma_T$, we need to understand how they transform under arbitrary holomorphic functions $f(\gamma)$, since that will allow us to `stitch' the fields together into global ones.

Given a holomorphic function $\varepsilon(\gamma)$, consider the operator
\begin{equation}
Q_{\varepsilon}=\oint\left(\beta \varepsilon(\gamma)+\varepsilon'(\gamma)p\theta\right)\ .
\end{equation}
Using the free-field OPEs, we have
\begin{equation}
\begin{split}
[Q_{\varepsilon},\gamma]=-\varepsilon(\gamma)\ ,&\quad [Q_{\varepsilon},\beta]=\varepsilon'(\gamma)\beta+\varepsilon''(\gamma)p\theta\ ,\\
[Q_{\varepsilon},\theta]=-\varepsilon'(\gamma)\theta\ ,&\quad[Q_\varepsilon,p]=\varepsilon'(\gamma)p\ .
\end{split}
\end{equation}
It is readily checked that $Q_{\varepsilon}$ is BRST closed and that the action \eqref{eq:ads3-free-fields} is invariant under the transformations generated by $Q_{\varepsilon}$, and so this is locally a symmetry of the worldsheet theory that acts on $\gamma$ as
\begin{equation}
\gamma\to\gamma-\varepsilon(\gamma)\ .
\end{equation}
The associated finite transformation law is
\begin{equation}
\begin{split}
\gamma\to f(\gamma)\ ,&\quad \beta\to \frac{1}{f'(\gamma)}\beta-\frac{f''(\gamma)}{f'(\gamma)^2}p\theta\ ,\\
\theta\to f'(\gamma)\theta\ ,&\quad p\to\frac{1}{f'(\gamma)}p\ .
\end{split}
\end{equation}
The transformation law for $\gamma$ is of course that of a coordinate on the boundary $\Sigma_T$ of $\text{AdS}_3$. The transformation law of $\theta$ is exactly that of a holomorphic vector field on $\Sigma_T$, while $p$ transforms like a holomorphic 1-form.

The inhomogeneous term in the transformation law for $\beta$ is a hint that there should be a more natural set of fields to work with. Indeed, we can consider redefining $\beta$ by
\begin{equation}
\hat{\beta}=\beta+\omega(\gamma)p\theta\ ,
\end{equation}
where $\omega(\gamma)$ is an as yet undetermined field whose transformation law is
\begin{equation}
\omega(\gamma)\to\frac{\omega(\gamma)}{f'(\gamma)}+\frac{f''(\gamma)}{f'(\gamma)^2}\ .
\end{equation}
Then, in terms of the new variable, the worldsheet action is
\begin{equation}
\frac{1}{2\pi}\int(\hat{\beta}\overline{\partial}\gamma+\hat{\bar\beta}\partial\bar\gamma+p(\overline{\partial}-\omega(\gamma)\overline{\partial}\gamma)\theta+\bar{p}(\partial-\bar{\omega}(\bar\gamma)\partial\bar\gamma)\bar\theta)\ ,
\end{equation}
and the transformation laws under holomorphic functions $f$ are
\begin{equation}
\begin{split}
\gamma\to f(\gamma)\ ,&\quad \hat\beta\to \frac{1}{f'(\gamma)}\hat\beta\ ,\\
\theta\to f'(\gamma)\theta\ ,&\quad p\to\frac{1}{f'(\gamma)}p\ ,
\end{split}
\end{equation}
so that $\hat\beta$ transforms like a holomorphic 1-form on $\Sigma_T$.

The field $\omega$ can be constructed as follows. Consider a metric $g_{\gamma\bar\gamma}\mathrm{d}\gamma\mathrm{d}\bar\gamma$ on $\Sigma_T$. Then the connection transforms under holomorphic coordinate transformations as
\begin{equation}
\Gamma\indices{^\gamma_\gamma_\gamma}\to\frac{1}{f'(\gamma)}\Gamma\indices{^\gamma_\gamma_\gamma}-\frac{f''(\gamma)}{f'(\gamma)^2}\ .
\end{equation}
Thus, we can identify $\omega(\gamma)=-\Gamma\indices{^\gamma_\gamma_\gamma}$, and the action takes the form (dropping the hat on $\hat\beta$ from here on out)
\begin{equation}
\frac{1}{2\pi}\int\left(\beta\overline{\partial}\gamma+\bar\beta\partial\bar\gamma+p\bar{D}\theta+\bar{p}D\bar{\theta}\right)\ ,
\end{equation}
where $\bar{D}$ is exactly the covariant derivative on $\Sigma_T$ pulled back to the worldsheet as introduced in Section \ref{sec:topological-string}. Thus, we conclude that the $\text{AdS}_3$ sigma model is precisely the topological A-model whose target is the boundary $\Sigma_T$ of $\text{AdS}_3$.

\subsection{Physical states and spectral flow}\label{sec:physical-states}

Now that we have introduced our worldsheet theory, the next step is to write down the spectrum of physical states.

The usual lore of topological string theory is that the BRST cohomology of the A-twisted string is isomorphic to the de Rham cohomology of the target. This is because of the fact that, under the formal identification
\begin{equation}
\beta\rightsquigarrow \frac{\partial}{\partial\gamma}\ ,\quad\theta\rightsquigarrow \mathrm{d}\gamma\ ,
\end{equation}
the BRST operator $G^++\bar{G}^+$ is given by the exterior derivative $\mathrm{d}$ on the target. However, as we will spell out below, there is a hole in this logic, and one can actually write down a much richer class of physical operators. From the point of view of the $\mathfrak{sl}(2,\mathbb{R})$ WZW model, these operators are obtained from the standard ones by \textit{spectral flow}.

\paragraph{Highest-weight states:} States in the worldsheet theory fall into representations of the mode algebra
\begin{equation}\label{eq:free-mode-algebra}
[\beta_m,\gamma_n]=-\delta_{m+n,0}\ ,\quad\{p_m,\theta_n\}=\delta_{m+n,0}\ .
\end{equation}
Highest-weight states in this theory are annihilated by the positive modes of all worldsheet fields and fall into representations of the zero mode algebra. A convenient basis is given by states $\ket{m}$ satisfying
\begin{equation}
\beta_0\ket{m}=m\ket{m+1}\ ,\quad\gamma_0\ket{m}=\ket{m-1}\ ,\quad p_0\ket{m}=0\ .
\end{equation}
The highest-weight states are spanned by the set $\{\ket{m},\theta_0\ket{m}\}$. For notational convenience, let us define
\begin{equation}
\ket{m,0}=\ket{m}\ ,\quad\ket{m,1}=\theta_0\ket{m+1}\ .
\end{equation}
The action of $G^+_0=(\beta\theta)_0$ on these states is simply
\begin{equation}
G^+_0\ket{m,0}=m\ket{m,1}\ ,\quad G^+_0\ket{m,1}=0\ .
\end{equation}
Thus, the BRST-closed states are $\ket{0,0}$ and $\ket{m,1}$. On the other hand, we note that $\ket{m,1}$ is BRST exact for all $m\neq 0$, and so the BRST cohomology in the highest-weight representation is two dimensional, spanned by the two states
\begin{equation}
\ket{0,0}\ ,\quad\ket{0,1}\ .
\end{equation}
Since physical states must have $L_0=0$, no descendants survive in the BRST cohomology.

In terms of the $\mathfrak{sl}(2,\mathbb{R})$ currents, the highest-weight states satisfy
\begin{equation}\label{eq:sl2r-highest-weight-action}
\begin{split}
J^3_0\ket{m,j}=m\ket{m,j}\ ,&\quad J^{\pm}_0\ket{m,j}=(m\pm j)\ket{m\pm 1,j}\ ,
\end{split}
\end{equation}
for $j=0,1$. The states $\ket{m,0}$ and $\ket{m,1}$ thus transform in spin $j=0$ and spin $j=1$ representations of $\mathfrak{sl}(2,\mathbb{R})$, respectively. The physical state $\ket{0,0}$ transforms in the trivial representation $\mathcal{I}$ of $\mathfrak{sl}(2,\mathbb{R})_0$, generated by $\ket{0,0}$ and all of its affine descendants. As we will discuss in more detail below, the state $\ket{0,1}$ is not a normalisable operator on the target, and thus should be discarded from the spectrum.

\paragraph{Spectral flow:} In addition to the highest-weight states described above, there is also an infinite tower of non-highest-weight states that can be constructed via `spectral flow'. The basic observation is that the automorphism
\begin{equation}
\begin{split}
\sigma^w(\gamma_n)=\gamma_{n+w}\ ,&\quad\sigma^{w}(\beta_n)=\beta_{n-w} \ ,\\
\sigma^w(\theta_n)=\theta_{n+w}\ ,&\quad\sigma^w(p_{n})=p_{n-w}
\end{split}
\end{equation}
leaves both the mode algebras \eqref{eq:free-mode-algebra} invariant. Thus, this automorphism can be used to generate new physical states out of old ones.

Given a state $\ket{\Psi}$, we denote its spectrally flowed image by $\ket{\Psi}^{w}$. The action of the free fields on $\ket{\Psi}^{w}$ is defined by composing the action of the free fields on $\ket{\Psi}$ with the spectral flow automorphism. Concretely,
\begin{equation}
\begin{split}
\gamma_{n}\ket{\Psi}^{w}=(\gamma_{n+w}\ket{\Psi})^{w}\ ,&\quad\beta_n\ket{\Psi}^{w}=(\beta_{n-w}\ket{\Psi})^{w}\ ,\\
\theta_n\ket{\Psi}^{w}=(\theta_{n+w}\ket{\Psi})^{w}\ ,&\quad p_{n}\ket{\Psi}^{w}=(p_{n-w}\ket{\Psi})^{w}\ .
\end{split}
\end{equation}
Spectral flow acts on the $\mathfrak{sl}(2,\mathbb{R})$ currents as
\begin{equation}
\sigma^w(J^3_{n})=J^3_n\ ,\quad \sigma^{w}(J^{\pm}_n)=J^{\pm}_{n\mp w}\ .
\end{equation}
Because spectral flow shifts the mode numbers of the free fields and $\mathfrak{sl}(2,\mathbb{R})$ currents, it generically creates new, non-highest-weight representations. For example, the state $\ket{m,j}^{w}$ satisfies
\begin{equation}
J^{+}_{w}\ket{m,j}^{w}=(m+j)\ket{m+1,j}^{w}\ ,
\end{equation}
and is therefore not highest-weight for $w>0$ (for $w<0$, one can simply play the same game with $J^-_{-w}$ instead of $J^+_{w}$).

Crucially, spectral flow leaves the BRST current $G^+$ invariant, and thus the spectrally flowed image of any physical state is also physical. Thus, starting from the trivial representation $\mathcal{I}$ of $\mathfrak{sl}(2,\mathbb{R})_0$, we can construct an infinite tower of BRST-invariant states living in the representations $\sigma^w(\mathcal{I})$. These are all non-highest-weight representations, with the exception of $\sigma^1(\mathcal{I})$ and $\sigma^{-1}(\mathcal{I})$. These are still highest-weight. Indeed, we have
\begin{equation}
J^3_0\ket{0,0}^{(1)}=0\ ,\quad J^-_0\ket{0,0}^{(1)}=0\ ,\quad J^+_0\ket{0,0}^{(1)}\neq 0\ .
\end{equation}
Thus, $\sigma^1(\mathcal{I})$ is the highest-weight representation spanned by
\begin{equation}
(J^+_0)^n\ket{0,0}^{(1)}\quad + \quad\text{affine descendants.}
\end{equation}
Similarly, $\ket{0,0}^{(-1)}$ is highest-weight but satisfies
\begin{equation}
J^3_0\ket{0,0}^{(-1)}=0\ ,\quad J^+_0\ket{0,0}^{(-1)}=0\ ,\quad J^-_0\ket{0,0}^{(-1)}\neq 0\ ,
\end{equation}
and so $\sigma^{-1}(\mathcal{I})$ is the representation spanned by
\begin{equation}
(J^-_0)^n\ket{0,0}^{(-1)}\quad + \quad\text{affine descendants.}
\end{equation}
These are just the discrete series representations $\mathcal{D}^{\pm}_{j=0}$, and so
\begin{equation}
\sigma^1(\mathcal{I})\cong\mathcal{D}^+_{j=0}\ ,\quad\sigma^{-1}(\mathcal{I})\cong\mathcal{D}^-_{j=0}\ .
\end{equation}

\paragraph{Modular-invariant spectrum:} Having constructed an infinite tower of physical states in a local patch of $\Sigma_T$, we can combine them into a modular-invariant spectrum for the worldsheet theory. We will take the simplest possibility, namely the diagonal modular invariant:
\begin{equation}\label{eq:full-spectrum-spectral-flow}
\bigoplus_{w=-\infty}^{\infty}\sigma^w(\mathcal{I})\otimes\sigma^w(\overline{\mathcal{I}})\ .
\end{equation}
A moment's thought reveals that this is really the only option that is consistent with a target space interpretation of our theory. Indeed, since $\gamma$ and $\bar\gamma$ are complex coordinates on the target Riemann surface $\Sigma_T$, one must be able to consider these fields as complex conjugates of each other. Thus, their OPEs with physical states must be consistent with this interpretation. Since we have
\begin{equation}
\gamma(z)\ket{0,0}^{w}\sim\mathcal{O}(z^w)\ ,
\end{equation}
any physical state must have the same amount of spectral flow in the left- and right-moving sectors.

\subsection{Vertex operators}

In Section \ref{sec:checks} we will be interested in computing correlation functions of spectrally flowed vertex operators. Thus, we need expressions for the vertex operators of physical states in terms of the worldsheet free fields.

This is most easily done for the highest-weight states. As mentioned above, the highest-weight states of the free field theory come in two representations of $\mathfrak{sl}(2,\mathbb{R})_0$, namely the spin $j=0$ representation and the $j=1$ representation. These states can be written in terms of the free fields relatively easily:
\begin{equation}
V^0_{m,0}=\gamma^{-m}\ ,\quad V^0_{m,1}=\gamma^{-m-1}\theta\ .
\end{equation}
Thus, the physical states picked out by the BRST cohomology are the states
\begin{equation}
V^0_{0,0}=1\ ,\quad V^0_{0,1}=\gamma^{-1}\theta\ .
\end{equation}
The latter state is singular on the target space, and thus can only be included in the spectrum if we remove $\gamma=0$ from the target. Otherwise, we should discard it.

\paragraph{Spectrally flowed vertex operators:} 

We can also write the spectrally flowed vertex operators in terms of the free fields. First, for a given integer $w>0$, we introduce the notation \cite{Dei:2023ivl}
\begin{equation}
\begin{split}
\delta_{w}(\gamma(z))&=\left(\prod_{r=0}^{w-1}r!\right)\delta(\gamma(z))\delta(\partial\gamma(z))\cdots\delta(\partial^{w-1}\gamma(z))\ ,\\
\delta_w(\theta(z))&=\left(\prod_{r=0}^{w-1}r!\right)^{-1}\theta(z)\partial\theta(z)\cdots\partial^{w-1}\theta(z)\ .
\end{split}
\end{equation}
We will frequently drop the $z$-dependence and simply write $\delta_w(\gamma)$ and $\delta_w(\theta)$. These operators are distributional in the free fields and allow us to write out the spectrally flowed states as
\begin{equation}
V^{w}_{m,0}=(\partial^{w}\gamma)^{-m}\delta_{w}(\gamma)\delta_{w}(\theta)\ ,\quad V^{w}_{m,1}=(\partial^w\gamma)^{-m-1}\delta_{w}(\gamma)\delta_{w+1}(\theta)\ ,
\end{equation}
so that the physical states are simply the spectrally flowed images of $\ket{0,0}$, namely
\begin{equation}
V_{0,0}^{w}=\delta_{w}(\gamma)\delta_{w}(\theta)\ .
\end{equation}
For negative $w$, we similarly have
\begin{equation}
V^{w}_{0,0}=\delta_{|w|}(\beta)\delta_{|w|}(p)\ .
\end{equation}

\paragraph{\boldmath The $x$-basis:} From a target space perspective, the vertex operator $V^{w}_{0,0}$ describes a string that is emitted from the point $\gamma=0$ on $\Sigma_T$. Of course, to compute worldsheet quantities that are dual to correlators in the gauge theory descriptions, we need vertex operators that describe the emission of a string from any point $x$ on the target. Locally, this can be achieved by moving to the so-called $x$-basis.

Recall that $J^+_0=\beta_0$ is the generator of space-time translations. This means that, given a physical state $\Phi$ that describes a string emitted at $\gamma=0$, we can translate this operator to describe a string emitted at $\gamma=x$ by conjugating with $e^{xJ^+_0}$. Using the relation
\begin{equation}
e^{xJ^+_0}\gamma(z)e^{-xJ^+_0}=\gamma(z)-x\ ,
\end{equation}
we are led to define the $x$-basis vertex operators
\begin{equation}
V_{0,0}^{w}(x;z)=\delta_w(\gamma-x)\delta_w(\theta)\ .
\end{equation}
Since we are mainly interested in the spectrally flowed image of the ground state, we simply write $V^{w}(x;z)$ when no confusion is possible. Including the right-moving sector as well, we have the operator
\begin{equation}
V^{w}(x,\bar{x};z,\bar{z})=\delta_w^{(2)}(\gamma-x)\delta^{(2)}_w(\theta)\ .
\end{equation}

Since the worldsheet and space-time theories are topological, one would expect that there should be no difference between $V^{w}(x;z)$ and $V^{w}(x';z)$ for two distinct points $x$ and $x'$. This is indeed the case, since the derivative
\begin{equation}
\partial_xV^w(x;z)=[\beta_0,V^w(x;z)]=[\{G^+_0,p_0\},V^{w}(x;z)]\propto[G^+_0,[p_0,V^{w}(x;z)\}\}
\end{equation}
is BRST-exact by the supersymmetric version of the Jacobi identity. Nevertheless, as we will soon see, introducing the $x$-basis will be crucial for computing correlation functions. The reason is that, even though the precise locations of vertex operators on $\Sigma_T$ are unimportant, since such locations are not topologically invariant, whether two vertex operators sit at the \textit{same} point is a topologically meaningful statement.

Finally, we note that, once we work in the $x$-basis, there is no need to consider spectrally flowed operators with $w<0$. This is because there is an outer automorphism of the $\mathfrak{sl}(2,\mathbb{R})_0$ algebra which acts as
\begin{equation}
\rho:J^{\pm}\to J^{\mp}\ ,\quad J^3\to -J^3\ .
\end{equation}
Moreover, this automorphism maps the $w$ spectrally flowed representation to the $-w$ spectrally flowed representation: $\rho\sigma^w\rho^{-1}=\sigma^{-w}$. This automorphism is realised geometrically by the inversion map $x\mapsto -1/x$, and thus we can always trade negative spectral flow for an $x$-basis operator inserted at $-1/x$. A subtle point is that, if we start with $x=0$, then the negatively spectrally flowed operator naturally sits at $x=\infty$. This really only makes sense if the target $\Sigma_T$ is a sphere, since otherwise $x=\infty$ is not necessarily a well-defined point. The conclusion is that negative spectral flow only really makes sense if $\Sigma_T$ is the Riemann sphere.

\subsection{The geometry of physical states}

So far, we have only written down the states that can be obtained from treating the target space $\Sigma_T$ locally. However, the spectrum of physical states also depends on the global structure of $\Sigma_T$, and in particular on the de Rham cohomology of $\Sigma_T$.

To understand how the spectrum of our worldsheet theory depends on the topology of $\Sigma_T$, let us first review the usual lore that associates a physical operator to each de Rham cohomology class on the target. As the standard argument goes, physical operators must satisfy $L_0=0$, and thus can only depend on $\gamma,\bar\gamma$ and $\theta,\bar\theta$, since these are the only worldsheet fields with vanishing conformal dimensions. Since $\theta$ and $\bar\theta$ are nilpotent, there are four possible types of physical vertex operators, depending on how many fermions they contain:
\begin{equation}
\begin{gathered}
f_{0,0}(\gamma,\bar\gamma)\ ,\\
f_{1,0}(\gamma,\bar\gamma)\theta\ ,\quad f_{0,1}(\gamma,\bar\gamma)\bar\theta\ ,\\
f_{1,1}(\gamma,\bar\gamma)\theta\bar\theta\ .
\end{gathered}
\end{equation}
Now, under the identification $\theta\rightsquigarrow\mathrm{d}\gamma$ and $\bar\theta\rightsquigarrow\mathrm{d}\bar\gamma$, the BRST operator acts as
\begin{equation}
G^+_0+\bar{G}^+_0\rightsquigarrow \frac{\partial}{\partial\gamma}\mathrm{d}\gamma+\frac{\partial}{\partial\bar{\gamma}}\mathrm{d}\bar\gamma\ ,
\end{equation}
which is nothing more than the de Rham operator on $\Sigma_T$. Thus, the BRST cohomology on the worldsheet is exactly the de Rham cohomology on the target.

However, as we have shown above, it is also possible to construct physical operators that fall outside of this class. Specifically, our physical spectrum \eqref{eq:full-spectrum-spectral-flow} instructs us to also include the spectrally flowed operators
\begin{equation} \label{eq:physical-fields-w}
V^{w}(x;z)=\delta_{w}^{(2)}(\gamma(z)-x)\delta_{w}^{(2)}(\theta(z)) \ .
\end{equation}
These operators are indeed BRST-closed but cannot be written in any of the above forms. The reason that they can evade the usual classification is that, while they depend on the derivatives $\partial^r\gamma$ and $\partial^r\theta$, they do so in a distributional way.

What, then, are the most general observables we can write down if we allow our operators to be distributional? Let's work in the left-moving sector for simplicity. The most general operator we can write down which depends only on $\gamma,\theta$ and their derivatives is of the form
\begin{equation}
f(\gamma,\partial\gamma,\ldots)\partial^{r_1}\theta\cdots\partial^{r_\ell}\theta \ ,
\end{equation}
where $r_{i}$ are distinct non-negative integers and $f$ is some (possibly distributional) function of $\gamma$ and its derivatives. Now, when evaluated at a given point on the worldsheet, we can formally think of $\gamma,\partial\gamma,\ldots$ as independent variables,\footnote{To formalise this treatment, we think of $\gamma,\partial\gamma,\ldots$ as jet coordinates for maps into the target space at the insertion point  \cite{Frenkel:2008vz}.} and make the identification
\begin{equation}
\partial^r\theta\rightsquigarrow\mathrm{d}(\partial^r\gamma)\ .
\end{equation}
In this language, the BRST operator $G^+$ acts as the differential operator
\begin{equation}
\mathrm{d}=\sum_{r=0}^{\infty}\frac{\partial}{\partial(\partial^r\gamma)}\mathrm{d}(\partial^r\gamma)\ .
\end{equation}
Thus, the BRST cohomology reduces to the cohomology of the operator $\mathrm{d}$. We will also find it useful to express $L_0$ in this language:
\begin{equation}
\begin{split}
L_0=\sum_{r=0}^{\infty}\left(r\frac{\partial}{\partial(\partial^r\gamma)}\partial^r\gamma+r\frac{\partial}{\partial(\mathrm{d}(\partial^r\gamma))}\mathrm{d}(\partial^r\gamma)\right)\ .
\end{split}
\end{equation}
A key result of Hodge theory is that, for every cohomology class of $G^+_0$, we can find a unique representative which is annihilated by $L_0$. Let us take for example the simple case of
\begin{equation}
f(\gamma,\partial\gamma,\ldots)\partial^r\theta\ .
\end{equation}
BRST closure of this state demands that $f$ only depends on $\partial^r\gamma$, while the Hodge condition $L_0=0$ reads
\begin{equation}
r\partial^r\gamma f'(\partial^r\gamma)+rf(\partial^r\gamma)=0\ .
\end{equation}
For $r=0$, this imposes no constraint on the form of $f$, and so the BRST cohomology is just the set of holomorphic 1-forms on $\Sigma_T$. On the other hand, for $r>0$, there are two possible forms for the function $f$:
\begin{equation}
f(\partial^r\gamma)=\frac{1}{\partial^r\gamma}\ ,\quad\text{or}\quad f(\partial^r\gamma)=\delta(\partial^r\gamma)\ .
\end{equation}
Only the latter is square normalisable on the space of maps $\gamma$, and so we disregard the former.

The conclusion of this discussion is that, if we include the right-moving sector, the full space of possible worldsheet operators that depend only on $\gamma,\theta$ and their derivatives is the ring generated by the de Rham cohomology $\text{H}^{\bullet}(\Sigma_T,\mathbb{C})$, and the distributional jet operators of the form
\begin{equation}
\delta(\partial^r\gamma)\partial^r\theta\ ,\quad \delta(\bar{\partial}^r\bar{\gamma})\bar\partial^r\bar\theta\ ,\quad r\geq 1\ .
\end{equation}
A consistent definition of the worldsheet theory, then, involves choosing a subset of these operators that is closed under operator products. The typical choice is to throw away all distributional operators and simply keep the ordinary de Rham cohomology as the spectrum. Our choice instead, inspired by the $\text{AdS}_3$ interpretation of the worldsheet theory \cite{Dei:2023ivl,Knighton:2023mhq,Knighton:2024qxd}, is to keep operators of the form
\begin{equation}\label{eq:worldsheet-operator-general}
\omega(\gamma,\bar\gamma,\theta,\bar\theta)\delta^{(2)}_{w-1}(\partial\gamma)\delta^{(2)}_{w-1}(\partial\theta)\ ,
\end{equation}
where $\omega$ is some element of the de Rham cohomology of $\Sigma_T$.

In this language, our $x$-basis observables are simply those for which $\omega$ is chosen to be the delta function $\delta^{(2)}(\gamma-x)\mathrm{d}\gamma\wedge\mathrm{d}\bar\gamma$, i.e. the Poincar\'e dual of the point $x$. However, as we will see below, operators corresponding to other choices of differential form $\omega$ are not only possible, but are required for understanding deformations of the worldsheet theory.

\subsection{The gauge/string duality}\label{sec:4.6}

We are now in a position to state the first main claim of this paper:
\begin{tcolorbox}
\textit{The topological string on $\Sigma_T$ is exactly dual to the grand canonical symmetric product orbifold $\text{Sym}(\cdot)$.}
\end{tcolorbox}
\noindent We will spend much of the rest of the paper gathering evidence for this claim by computing worldsheet observables and showing that they precisely reproduce the corresponding observables in the trivial symmetric product orbifold.

Inspired by the known holographic relationship between the symmetric product of $\mathbb{T}^4$ and type IIB string theory on $\text{AdS}_3\times\text{S}^3\times\mathbb{T}^4$, we are led to conjecture that the worldsheet operators $V^{w}(x;z)$ in the $x$-basis are dual to single-cycle twist fields $\sigma_w$ in the symmetric product orbifold:
\begin{equation}
V^{w}(x,\bar{x};z,\bar{z})\leftrightsquigarrow\sigma_w(x,\bar{x})\ .
\end{equation}
More generally, for a 2-form $\omega$ on $\Sigma_T$, we propose the following correspondence for non-local operators associated with single cycles
\begin{equation}\label{eq:nonlocal-dictionary}
\int_{\Sigma_T}\mathrm{d}^2x\,\omega(x,\bar{x})V^{w}(x;z)\leftrightsquigarrow\int_{\Sigma_T}\mathrm{d}^2x\,\omega(x,\bar{x})\sigma_w(x,\bar{x})\ .
\end{equation}
Note that the integral over $x$ on the worldsheet side can be done with the help of the delta function $\delta^{(2)}(\gamma-x)$, which allows us to state this duality in terms of the more general unintegrated worldsheet operators introduced in equation \eqref{eq:worldsheet-operator-general}
\begin{equation} \label{4.80}
\omega(\gamma,\bar\gamma)\delta^{(2)}_{w-1}(\partial\gamma)\delta^{(2)}_{w}(\theta)\leftrightsquigarrow\int_{\Sigma_T}\mathrm{d}^2x\,\omega(x,\bar{x})\sigma_w(x,\bar{x}) \ .
\end{equation}
In Section \ref{sec:symm-to-ym} we showed that free chiral $2$D Yang-Mills is obtained from the trivial symmetric orbifold through the Ricci scalar deformation $\mathcal{D}_n = \log \widehat{\Omega}_n$ at each fixed degree $n$. To see this field more explicitly, first recall that the twist fields are normalised such that $\sigma_{v}$ is of order $g_s^{b(v)}=N^{-b(v)}$, see the discussion below \eqref{eq:grand-corr-formula}. We can now use \eqref{eq:log-omega} to write the first few terms
\begin{equation} \label{eq:log-omega-expansion}
  \begin{split}
    \mathcal{D}_n = \log{\widehat{\Omega}_n} &= \sigma_2
    + \Big[ \sigma_3 + \sigma_{2,2} - \tfrac{1}{2}\,\sigma_2^{\,2} \Big] \\ & + \Big[ \sigma_4 + \sigma_{3,2} + \sigma_{2,2,2} - \sigma_2\,\sigma_3 - \sigma_2\,\sigma_{2,2} + \tfrac{1}{3}\,\sigma_2^{\,3} \Big] + \cdots \ ,
  \end{split}
\end{equation}
where $\sigma_{w_1,\cdots,w_m}$ denote twist fields with disjoint cycles of lengths $w_1$ to $w_m$. In particular, the products of twist fields, such as $\sigma_2^{2}$, are evaluated using the fusion rules of the symmetric orbifold and are again linear combinations of the identity, and of twist fields with single and disjoint cycles, e.g.\
\begin{equation} \label{eq:fusion-rule-sigma-2}
  \sigma_2^{2} = 2\,\sigma_{2,2} + 3\,\sigma_3 + {n \choose 2}\,g_s^2 \ .
\end{equation}
Thus, it is enough to understand the worldsheet prescription for deforming the space-time theory by twist fields with only single or disjoint cycles. We will explain the identity operator in \eqref{eq:fusion-rule-sigma-2} below. Given these, let us begin by considering $\sigma_2$ in \eqref{eq:log-omega-expansion} and then generalise to disjoint twist fields; the discussion for other single-cycle twist fields is identical. The $\sigma_2$ contribution to the Ricci scalar deformation studied in Section~\ref{sec:tqft-deformation} is
\begin{equation} \label{eq:twist-2-part}
\frac{1}{4\pi}\int_{\Sigma_T}\mathrm{d}^2x\sqrt{h}R_h(x,\bar{x})\sigma_2(x,\bar{x})\ .
\end{equation}
What does this deformation look like from the worldsheet side? Recall that given a local physical operator $\mathcal{O}$ on the worldsheet, one can always construct an integrated operator by `descending' with $G^-$:
\begin{equation}
\int_{\Sigma_W} \text{d}^2 z \, G^{-}_{-1}\bar{G}^-_{-1}\mathcal{O}\ .
\end{equation}
In fact, the integrated vertex is BRST-invariant and defines a \textit{local} deformation
of the worldsheet theory. Following the dictionary \eqref{eq:nonlocal-dictionary}, we can find an integrated operator on the worldsheet corresponding to the leading deformation operator \eqref{eq:twist-2-part} in the symmetric product orbifold. Specifically, we have
\begin{equation}\label{eq:worldsheet-deformation-proposal}
\frac{1}{4\pi}\int_{\Sigma_T}\mathrm{d}^2x\sqrt{h}R_h\int_{\Sigma_W} \text{d}^2 z \, G^{-}_{-1}\bar{G}^{-}_{-1}V^2(x,\bar{x};z,\bar{z})\ .
\end{equation}
Recalling that $G^-=-p\partial\gamma$, we can compute the descendant of $V^2$ using the OPEs 
\begin{equation}
\begin{split}
p(w)\delta_2(\theta(z))&\sim-\frac{\theta(z)}{(z-w)^2}+\frac{\partial \theta(z)}{(w-z)}+\cdots\ ,\\
\partial\gamma(w)\delta_2(\gamma(z)-x)&\sim(w-z)\partial^2\gamma(z)\delta_2(\gamma(z)-x)+\cdots\ ,\\
\end{split}
\end{equation}
from which we find
\begin{equation} \label{eq:integration-of-x-vertex}
G_{-1}^{-}\bar{G}_{-1}^{-}V^{2}(x,\bar{x};z,\bar{z})=\partial^2\gamma(z)\bar\partial\,^2\bar\gamma\,\delta^{(2)}_2(\gamma(z)-x)\theta(z)\bar\theta(\bar{z})\ .
\end{equation}
Thus, the deformation operator \eqref{eq:worldsheet-deformation-proposal} can be written as
\begin{equation}\label{eq:worldsheet-deformation-operator}
\frac{1}{4\pi}\int_{\Sigma_W}\mathrm{d}^2z\sqrt{h}R_h(\gamma,\bar\gamma)\partial^2\gamma\,\bar\partial^2\bar\gamma\,\delta^{(2)}(\partial\gamma)\theta\bar\theta\ .
\end{equation}
A similar argument shows that the worldsheet deformations associated with single-cycle operators in $\mathcal{D}_n$ are all local.

As discussed below \eqref{eq:log-omega-expansion}, it remains to understand the worldsheet deformation of disjoint cycle twist operators. In order to study this question, let us consider a twist field inserted at position $(x,\bar{x})$ in space-time with two disjoint cycles with lengths $w_1$ and $w_2$, which we denote as $\sigma_{w_1,w_2}(x,\bar{x})$. Suppressing the coefficient of $\sigma_{w_1,w_2}$ in $\mathcal{D}_n$, its contribution to Ricci scalar deformation, similar to \eqref{eq:twist-2-part}, is
\begin{equation} \label{eq:disjoint-cycles}
\frac{1}{4\pi}\int_{\Sigma_T}\mathrm{d}^2x\sqrt{h}R_h(x,\bar{x})\sigma_{w_1,w_2}(x,\bar{x})\ .
\end{equation}
We would now like to understand what this deformation looks like from the worldsheet perspective. Recall that a twist field of length $w$ inserted at $x$ corresponds to a point $z$ on the covering surface where the covering map $\gamma$ locally has degree $w$. Therefore, for two disjoint cycles of lengths $w_1$ and $w_2$, one has two distinct points $z_1$ and $z_2$ which are mapped to the same point on the target space. Indeed, the covering map $\gamma$ locally has degree $w_1$ at $z_1$ and $w_2$ at $z_2$. This motivates the following identification of the worldsheet vertex operator corresponding to $\sigma_{w_1,w_2}$:
\begin{equation}
V^{w_1}(x,\bar{x};z_1,\bar{z}_1) V^{w_2}(x,\bar{x};z_2,\bar{z}_2)\leftrightsquigarrow\sigma_{w_1,w_2}(x,\bar{x})\ .
\end{equation}
Similar to eqs.~\eqref{eq:nonlocal-dictionary} and \eqref{4.80}, and as explained before \eqref{eq:integration-of-x-vertex}, one can then integrate over $x$ to obtain the worldsheet deformation operator as\footnote{If $w_1=w_2$, there is an additional factor of $(1/2)$ in \eqref{eq:worldsheet-deformation-operator-all}, as $z_1$ and $z_2$ are indistinguishable.}
\begin{equation}\label{eq:worldsheet-deformation-operator-all} 
  \begin{split}
    \frac{1}{4\pi}\int_{z_1\neq z_2}\mathrm{d}^2z_1\mathrm{d}^2z_2\,(\sqrt{h}R_h)(\gamma(z_1),\bar\gamma(\bar z_1))\,\delta^{(2)}(\gamma(z_1)-\gamma(z_2))&\\
    \times\prod_{i=1}^{2}\left[\partial^{w_i}\gamma(z_i)\,\bar\partial^{w_i}\bar\gamma(\bar z_i)\,\delta^{(2)}_{w_i-1}(\partial\gamma(z_i))\,\delta^{(2)}_{w_i-1}(\theta(z_i))\right]&\ .
  \end{split}
\end{equation}
This shows that the worldsheet deformation of disjoint cycles induces \textit{non-local} deformations on the worldsheet. Note that the symmetric orbifold is dual to a WZW background --- in the supersymmetric context this implies that the AdS space is supported by NS-NS flux --- whereas gauge theories such as ${\cal N}=4$ SYM in 4D arise from backgrounds with pure R-R flux. As such it is maybe not so surprising that 2D YM requires a non-local deformation of the WZW background. Incidentally, something similar seems to happen for the 2D duals with RR flux that involve symmetric orbifolds that are not symmetric product orbifolds, see \cite{GG}.

It remains to discuss the $n$-dependent identity factors appearing in \eqref{eq:fusion-rule-sigma-2}. As expected from string theory, these are reproduced from the vertex operator $V^{1}(x,\bar{x};z,\bar{z})$. For instance, setting $w_1=w_2=1$ in \eqref{eq:worldsheet-deformation-operator-all} and performing the integrals, one recovers the factor ${n\choose 2}$ in \eqref{eq:fusion-rule-sigma-2}, where $n$ is the degree of the map $\gamma$. To see this explicitly, we note that, if $x$ is not a branch point of $\gamma$ (i.e. when $w=1$), the integral
\begin{equation}
\int_{\Sigma_W}\mathrm{d}^2z_1\,|\partial\gamma(z_1)|^2\delta^{(2)}(\gamma(z_1)-x)
\end{equation}
computes the number of preimages $\gamma^{-1}(x)$ on the worldsheet, i.e. $n$. Similarly, the double integral
\begin{equation}
\int_{z_1\neq z_2}\mathrm{d}^2z_1\mathrm{d}^2z_2\,|\partial\gamma(z_1)|^2|\partial\gamma(z_2)|^2\delta^{(2)}(\gamma(z_1)-x)\delta^{(2)}(\gamma(z_2)-x)
\end{equation}
counts the number $n(n-1)$ of pairs of preimages $z_1,z_2\in\gamma^{-1}(x)$ such that $z_1\neq z_2$. The dictionary for single cycles in \eqref{eq:worldsheet-deformation-operator} and for two disjoint cycles in \eqref{eq:worldsheet-deformation-operator-all} extends to all operators in $\mathcal{D}_n$ in \eqref{eq:log-omega-expansion}. Specifically, they can all be written in terms of multi-local operators of the form
\begin{equation}
\begin{split}
\frac{1}{4\pi}\int_{\Sigma_T}&\mathrm{d}^2x\int_{z_1\neq \cdots\neq z_k}\mathrm{d}^2z_1\cdots\mathrm{d}^2z_k\sqrt{h}R_h(x)\\
&\times\prod_{i=1}^{k} \, \Bigl|\frac{\partial^{w_i}\gamma(z_i)}{(w-1)!}\Bigr|^2\delta^{(2)}_{w_i}(\gamma(z_i)-x)\delta^{(2)}_{w_i-1}(\theta(z_i))\ .
\end{split}
\end{equation}
We are now in a position to state the second main claim of this paper:
\begin{tcolorbox}
\textit{The worldsheet dual to free, chiral, two-dimensional Yang-Mills theory is the topological string on $\Sigma_T$ deformed by the worldsheet dual of \eqref{eq:log-omega}.}
\end{tcolorbox}
\noindent This claim essentially follows from the equivalence between the topological string on $\Sigma_T$ and the symmetric product, since the steps used to reproduce the 2D Yang-Mills partition function and correlators upon deformation will be entirely equivalent to those laid out in Section \ref{sec:symm-to-ym}.

\section{Matching worldsheet and boundary observables} \label{sec:checks}

Our goal now is to test the proposed duality between the topological string on $\Sigma_T$ and the trivial symmetric product. The fundamental observables on the worldsheet that we want to match are genus-$g$ correlators of physical states. Given a physical state $\Phi$, we can define the integrated vertex operator
\begin{equation}
\int_{\Sigma}G^{-}_{-1}\bar{G}^{-}_{-1}\Phi\ .
\end{equation}
For $n$ physical states $\Phi_1,\ldots,\Phi_n$, we can define their genus-$g$ correlator
\begin{equation}\label{eq:genus-g-correlation-function}
\Braket{\Braket{\Phi_1\cdots\Phi_n}}_g=\int_{\mathcal{M}_{g}}\left\langle\prod_{\alpha=1}^{3g-3}|(G^{-},\mu_{\alpha})|^2\prod_{i=1}^{n}\int_{\Sigma} G^{-}_{-1}\bar{G}^{-}_{-1}\Phi_i\right\rangle\ ,
\end{equation}
where $\mu_{1},\ldots,\mu_{3g-3}$ are Beltrami differentials and the pairing between $\mu_{\alpha}$ and $G^-$ is
\begin{equation}
(G^-,\mu_{\alpha})=\int_{\Sigma}G^-\mu_{\alpha}\ .
\end{equation}
When there are no operators inserted, then we instead compute the free energy
\begin{equation}
\mathcal{F}_g=\int_{\mathcal{M}_{g,0}}\left\langle\prod_{\alpha=1}^{3g-3}|(G^-,\mu_{\alpha})|^2\right\rangle\ .
\end{equation}
The goal of the remainder of this section will be to show that the worldsheet correlators and free energy exactly reproduce the correlators and partition function of the symmetric product orbifold. The fundamental mechanism behind this matching is one familiar from the study of topological string theory, namely that the worldsheet correlation functions localise onto the space of holomorphic maps from the worldsheet to the target.

\subsection{Localisation to Hurwitz space} \label{sec:amplitudes-localisation}

We will specifically look at the correlation functions of spectrally flowed operators in the $x$-basis, i.e. we will consider correlation functions of the form
\begin{equation}
\Braket{\Braket{V^{w_1}(x_1)\cdots V^{w_n}(x_n)}}_g\ .
\end{equation}
We will focus on the case $g>0$ and return to the $g=0$ case in Section \ref{sec:sphere}. 

We will study these correlators in the path integral formalism, which will require us to compute the path integral
\begin{equation}
\int_{\mathcal{M}_{g}}\int\mathcal{D}(\beta,\gamma)\int\mathcal{D}(p,\theta)\prod_{\alpha=1}^{3g-3}|(G^-,\mu_{\alpha})|^2\prod_{i=1}^{n}\int_{\Sigma}G^-_{-1}\bar{G}^{-}_{-1}V^{w_i}(x_i;z_i)\,e^{-S[\beta,\gamma]-S[p,\theta]}\ .
\end{equation}
A particularly nice feature of our worldsheet theory is that the vertex operators $V^{w_i}$ and the descendant operators $G^-$ factorise into $(\beta,\gamma)$ and $(p,\theta)$ pieces. Thus, naively, it seems like we can perform the integrals over the free fields separately.

However, we must be careful, since, while the vertex operators factorise, the action does not. Specifically, since the kinetic term $p\bar{D}\theta$ is defined by the pullback of the covariant derivative by $\gamma$, the $p,\theta$ action is secretly also a function of $\gamma$. This means that we have to be careful of the order of integration.

\paragraph{\boldmath Integrating out $\beta$:} Since neither the $p,\theta$ action nor the measure on $\mathcal{M}_{g,n}$ depends on the field $\beta$, we can simply integrate it out first. Formally, since the kinetic term in the action is simply $\beta\overline{\partial}\gamma+\bar\beta\partial\bar\gamma$, $\beta$ is nothing more than a Lagrange multiplier, and integrating it out gives the functional delta function
\begin{equation}
\int\mathcal{D}\beta\,e^{-S[\beta,\gamma]}=\delta[\overline{\partial}\gamma]
\end{equation}
that restricts the path integral over $\gamma$ to just those maps which are holomorphic. For a fixed complex structure on $\Sigma$, let $\mathcal{F}_N(\Sigma,\Sigma_T)$ denote the space of holomorphic maps $\gamma:\Sigma\to\Sigma_T$ of degree $N$. The dimension of this space can vary with the complex structure of $\Sigma$. However, we can assign a `virtual' dimension to it, which roughly counts the number of degrees of freedom minus the number of constraints that a holomorphic map must satisfy to exist.\footnote{See Section~5.2 of \cite{Vonk:2005} for a discussion of similar counting arguments in topological string theory.} For fixed $N$, the virtual dimension can be computed by the Riemann-Roch formula to be\footnote{This is seen as follows. Given a map $\gamma$, the tangent space to $\mathcal{F}_N(\Sigma,\Sigma_T)$ is a holomorphic deformation $\delta\gamma$, i.e. a holomorphic section of the line bundle $\gamma^*\text{T}\Sigma_T$ over $\Sigma$. The virtual dimension of the space of holomorphic sections is computed by the Riemann-Roch theorem to be
\begin{equation*}
\text{dim}\,\text{H}^0(\gamma^*\text{T}\Sigma_T,\Sigma)-\text{dim}\,\text{H}^1(\gamma^*\text{T}\Sigma_T,\Sigma)=N(2-2G)+1-g\ .
\end{equation*}}
\begin{equation}\label{eq:fn-dimension}
\text{vdim}\,\mathcal{F}_N(\Sigma,\Sigma_T)=N(2-2G)+1-g\ .
\end{equation}
After integrating out $\beta$, we are formally left with the integral
\begin{equation}\label{eq:path-integral-intermediate}
\sum_{N=0}^{\infty}\int_{\mathcal{M}_{g}}\int_{\mathcal{F}_N(\Sigma,\Sigma_T)}\int\mathcal{D}(p,\theta)\prod_{\alpha=1}^{3g-3}|(G^-,\mu_{\alpha})|^2\prod_{i=1}^{n}\int_{\Sigma}G^-_{-1}\bar{G}^{-}_{-1}V^{w_i}(x_i;z_i)\,e^{-S[p,\theta]}\ .
\end{equation}
Next, we can combine the integral over $\mathcal{M}_{g,n}$ with the integral over holomorphic maps $\mathcal{F}_N(\Sigma,\Sigma_T)$ into a single integral over the moduli space
\begin{equation}
\mathcal{H}_{g,n,N}(\Sigma_T)=\{(\Sigma,\gamma):\gamma:\Sigma\to\Sigma_T\text{ holomorphic of degree }N\}
\end{equation}
of holomorphic curves into $\Sigma_T$. Formally, this moduli space has the structure of a fibre bundle
\begin{equation}
\begin{tikzcd}
\mathcal{F}_N(\Sigma,\Sigma_T) \arrow[r] & \mathcal{H}_{g,n,N}(\Sigma_T) \arrow[d]\\
 & \mathcal{M}_{g,n} 
\end{tikzcd}
\end{equation}
As such, the dimension of $\mathcal{H}_{g,n,N}(\Sigma_T)$ is given by the sum of the dimensions of $\mathcal{F}_N(\Sigma,\Sigma_T)$ and $\mathcal{M}_{g,n}$, namely
\begin{equation}\label{eq:hng-dimension}
\text{dim}\,\mathcal{H}_{g,n,N}(\Sigma_T)=N(2-2G)+2g-2+n\ .
\end{equation}

\paragraph{\boldmath The $p,\theta$ path integral:} The $p,\theta$ part of the path integral computing \eqref{eq:genus-g-correlation-function} vanishes unless the numbers of $\theta$ and $p$ zero modes are chosen correctly. Specifically, there are $\sum_{i}(w_i-1)$ zero modes for $\theta$ coming from the integrated vertex operators and $3g-3$ zero modes for $p$ coming from the insertions of $G^-$ at the Beltrami differentials. For the Gaussian integral to be non-zero, the difference between these two numbers has to be equal to the index of the differential operator $\bar{D}$ appearing in the action \eqref{eq:topological-action-main}:
\begin{equation}\label{eq:fermion-zero-modes}
\dim \text{ker}\, \bar{D}- \dim \text{coker}\, \bar{D}=\sum_{i=1}^{n}(w_i-1)-3g+3\ .
\end{equation}
On the other hand, we know that $\bar{D}$ is the pullback of the covariant derivative on $\Sigma_T$ by the map $\gamma$. The Riemann-Roch formula then independently calculates the index as
\begin{equation}\label{eq:riemann-roch}
\dim \text{ker}\, \bar{D}- \dim \text{coker}\, \bar{D}=\text{deg}(\gamma^*\text{T}\Sigma_T)+1-g\ ,
\end{equation}
where $\gamma^*\text{T}\Sigma_T$ is the pullback of the tangent bundle of $\Sigma_T$ to the worldsheet. The degree of this bundle depends on an extra bit of topological data, namely the degree $N$ of $\gamma$, i.e. the number of times the worldsheet wraps $\Sigma_T$. Since $\gamma$ is fixed to be holomorphic, we necessarily have $N>0$ and
\begin{equation}
\text{deg}(\gamma^*\text{T}\Sigma_T)=N(2-2G)\ .
\end{equation}
Putting together \eqref{eq:fermion-zero-modes} and \eqref{eq:riemann-roch}, we find the constraint
\begin{equation}\label{eq:riemann-hurwitz-zero-mode}
N(2-2G)=2-2g+\sum_{i=1}^{n}(w_i-1)\ .
\end{equation}
That is, for a fixed set of spectral flows $w_i$, the sum over $N$ in \eqref{eq:path-integral-intermediate} only receives the contribution for a fixed value of $N$ determined by the above zero-mode constraint. For this particular choice of $N$, the dimension of the remaining part of the path integral over the worldsheet moduli and the map $\gamma$ is found by plugging $N$ into \eqref{eq:hng-dimension}:
\begin{equation}
\text{dim}\,\mathcal{H}_{g,n,N}(\Sigma_T)=\sum_{i=1}^{n}w_i\ .
\end{equation}

\paragraph{Localisation to Hurwitz space:} Finally, we note that there are precisely $\sum_{i=1}^{n}w_i$ delta functions remaining in the path integral, namely those coming from the spec\-tral\-ly flowed vertex operators $V^{w_i}(x_i;z_i)$. These delta functions reduce the path integral to a finite sum over the Hurwitz space
\begin{equation}
\mathcal{H}^{w_1,\ldots,w_n}_{g,n}(\Sigma_T)
\end{equation}
of branched holomorphic maps $\gamma:\Sigma\to\Sigma_T$ with degree $N$ determined by the Riemann-Hurwitz formula \eqref{eq:riemann-hurwitz-zero-mode} and which locally look like
\begin{equation}
\gamma(z)\sim x_i+\mathcal{O}((z-z_i)^{w_i})
\end{equation}
in a neighbourhood of the preimage $z_i$ of the branch points $x_i$. These are \textit{exactly} the covering maps appearing in the calculation of the correlators of the trivial symmetric product orbifold. The localisation of the path integral to these maps is precisely the mechanism behind the equivalence of these two theories. While we were schematic here, we will work out this equivalence in explicit detail for two specific examples: the torus partition function, see Section~\ref{sec:torus}, and the sphere correlation functions, see Section~\ref{sec:sphere}.

\paragraph{\boldmath Localisation in the $\mathfrak{sl}(2,\mathbb{R})_0$ WZW model:} Before moving on to explicit worldsheet calculations, let us take a moment to compare the localisation phenomenon observed above from the path integral to the known localisation of worldsheet correlators in the $\mathfrak{sl}(2,\mathbb{R})_k$ WZW model. Specifically, it was shown in \cite{Eberhardt:2019ywk,Eberhardt:2020akk} that correlation functions of spectrally flowed primary operators localise to the space of branched covering maps if the $\mathfrak{sl}(2,\mathbb{R})$ spins of those operators satisfy the constraint
\begin{equation}\label{eq:j-constraint-main}
\sum_{i=1}^{n}j_i=\frac{k}{2}(n+2g-2)-(n+3g-3)\ .
\end{equation}
Since our worldsheet theory is a topologically-quantised version of the $\mathfrak{sl}(2,\mathbb{R})_0$ WZW model, we should expect that \eqref{eq:j-constraint-main} is satisfied for our correlation functions \eqref{eq:genus-g-correlation-function}. Recall that each of our vertex operators has $j_i=0$, and so naively it looks like the correlator \eqref{eq:genus-g-correlation-function} has $\sum_{i=1}^{n}j_i=0$. However, the $G^-$ insertions that are used to define the correlation functions actually carry $\mathfrak{sl}(2,\mathbb{R})$ spin $j=-1$. Thus, the total $\mathfrak{sl}(2,\mathbb{R})$ spin in the correlator is
\begin{equation}
\sum_{i=1}^{n}j_i+\sum_{\alpha=1}^{n+3g-3}(-1)=-(n+3g-3)\ ,
\end{equation}
which agrees with the constraint \eqref{eq:j-constraint-main} for $k=0$.

\subsection{The torus partition function} \label{sec:torus}

In this section we will calculate the torus string partition function for $g=G=1$. Since both $p$ and $\theta$ have zero modes at $g=1$, some care must be taken in defining the torus partition function of our topological string theory. The correct prescription is to define
\begin{equation}
\mathcal{F}_{g=1}=\int_{\mathcal{F}}\frac{\mathrm{d}^2\tau}{\tau_2}Z(t,\tau)\ ,
\end{equation}
where $Z(t,\tau)$ is the torus partition function of the topological sigma model with a single extra operator insertion
\begin{equation}
Z(t,\tau)=\int\mathcal{D}(\beta,\gamma,p,\theta)(p\,\theta)(0)(\bar{p}\,\bar{\theta})(0)\,e^{-S[\beta,\gamma,p,\theta]}\ ,
\end{equation}
which soaks up the fermionic zero modes.\footnote{This prescription is analogous to that of the $b,c$ ghost system in bosonic string theory, see Section 7.3 of \cite{Polchinski:1998rq}.} Here, $t$ and $\tau$ are the modular parameters of the target and worldsheet tori, respectively.

Now, a natural way to construct a torus target space is to start with $\mathbb{C}$, and make the identifications
\begin{equation}
\gamma\sim\gamma+1\sim\gamma+t \ ,
\end{equation}
where $t$ is the modular parameter of the boundary torus. In order to derive the partition function, we first consider the following action
\begin{equation}
S_{\lambda}=\frac{1}{2\pi}\int(\beta\overline{\partial}\gamma+\bar\beta\partial\bar\gamma+p\overline{\partial}\theta+\bar{p}\partial\bar\theta-\lambda\beta\bar\beta) \ ,
\end{equation}
and then take the limit $\lambda \to 0^+$. This is precisely the type of deformation that arises when considering the single-trace $T\bar{T}$-deformation from the boundary CFT. Here we will use this as a tool to calculate the partition function. Note that we have used that the worldsheet torus is flat in replacing $D\to\partial$ and $\bar{D}\to\overline{\partial}$ in the action.

Next, we integrate out $\beta$ and $\bar\beta$, leaving the second-order action
\begin{equation}
S_{\lambda}=\frac{1}{2\pi\lambda}\int\partial\bar\gamma\overline{\partial}\gamma+\frac{1}{2\pi}\int(p\overline{\partial}\theta+\bar{p}\partial\bar\theta) \ .
\end{equation}
The integral over $p,\theta$ can be done immediately by computing the correlator
\begin{equation}
\braket{(p\,\theta)(0)(\bar{p}\,\bar{\theta})(0)}=|\eta(\tau)|^4\ ,
\end{equation}
see equation (7.2.25) of \cite{Polchinski:1998rq}. Next, the path integral over $\gamma$ must be computed: since the action is quadratic, this is easily done by the saddle-point approximation. Classical solutions are labelled by a set of four integers $a,b,c,d$ and take the form
\begin{equation}
\gamma=\left(\frac{(at+b)-(ct+d)\bar\tau}{2i\tau_2}\right)z-\left(\frac{(at+b)-(ct+d)\tau}{2i\tau_2}\right)\bar{z}+\gamma_0 \ ,
\end{equation}
for some constant $\gamma_0$. The on-shell action for this configuration is
\begin{equation}
\frac{1}{2\pi\lambda}\int|\overline{\partial}\gamma|^2=\frac{\pi|(at+b)-(ct+d)\tau|^2}{2\lambda\tau_2} \ ,
\end{equation}
and so the saddle-point approximation for the string partition function gives
\begin{equation}
Z(t,\tau)=\sum_{a,b,c,d\in\mathbb{Z}}|\eta(\tau)|^4\times\frac{t_2}{4\lambda\tau_2|\eta(\tau)|^4}\times\exp\left(-\frac{\pi|(at+b)-(ct+d)\tau|^2}{2\lambda\tau_2}\right) \ .
\end{equation}
Here $t_2$ arises from integration over the zero mode $\gamma_0$, while $1/(4\lambda\tau_2|\eta(\tau)|^4)$ is the one-loop determinant of the $(\gamma,\bar\gamma)$ system, obtained from the standard compact-boson formulae.

In order to compute the genus-1 free energy, we have to integrate this over $\tau$:
\begin{equation}
\int_{\mathcal{F}}\frac{\mathrm{d}^2\tau}{\tau_2}Z(t,\tau) \ .
\end{equation}
This integral is precisely computable: the integral over the fundamental domain can be traded for an integral over the upper-half-plane using the `unfolding trick' \cite{Rankin_1939,Kuijk1973-bo,Polchinski:1985zf}, provided that one replaces the sum over $a,b,c,d$ with a sum over matrices of the form
\begin{equation}
\begin{pmatrix}
a & b\\
0 & d
\end{pmatrix}\ ,\quad b\in\mathbb{Z}_d \ .
\end{equation}
The resulting integral over the upper-half-plane is just
\begin{equation}
 \lim_{\lambda\to 0^+} \frac{t_2}{4\lambda}\int_{\mathbb{H}^2} \frac{\mathrm{d}^2\tau}{\tau_2^2} \exp\left(-\frac{\pi|at+b-d\tau|^2}{2\lambda\tau_2}\right)=\frac{1}{2 a d} \ , 
\end{equation}
for $ad>0$, while the integral vanishes for $ad<0$. Thus, we are left with the partition function\footnote{The additional factor of $2$ is because the sum runs over all integers $a,b,c,d \in \mathbb{Z}$, and there is a symmetry in sending them to $(-a,-b,-c,-d)$. There is also an additional contribution coming from $a=d=0$, which merely contributes a divergent additive constant, and which we will thus ignore.}
\begin{equation}
\sum_{a,d=1}^{\infty}\sum_{b=0}^{d-1}\frac{1}{ad} \ ,
\end{equation}
which indeed counts the number of unbranched covers of the torus up to automorphism, see e.g.\ \cite{Dijkgraaf:1996xw}. This sum strictly speaking diverges, but can be regulated by adding a chemical potential which keeps track of the degree of each covering map. This can be done by adding to the action a term of the form
\begin{equation}
\frac{\mu}{t_2}\int|\partial\gamma|^2\ .
\end{equation}
As $\lambda\to 0^+$, for each topological class of maps $\gamma$, this term evaluates to $\mu\,ad$, and so its inclusion in the action leads to a partition function of the form
\begin{equation}
\sum_{a,d=1}^{\infty}\sum_{b=0}^{d-1}\frac{e^{-\mu ad}}{ad}=-\sum_{d=1}^{\infty}\log(1-e^{-\mu d})\ .
\end{equation}

\subsection{The sphere correlators} \label{sec:sphere}
Finally, we explicitly calculate the correlators in the case where both the worldsheet and target space have genus $g=G=0$. In this case, the correlator corresponding to \eqref{eq:genus-g-correlation-function} needs to be modified, since there is a residual $\text{SL}(2,\mathbb{C})$ symmetry that can be used to fix the locations of three of the operator insertions. Just as in bosonic string theory, the appropriate prescription is to leave 3 vertex operators unintegrated, i.e. to consider the correlation function
\begin{equation} \label{eq:tree-level-corr-formula}
\Braket{\Braket{\Phi_1\cdots\Phi_n}}_0=\Braket{\prod_{j=1}^{3}\Phi_j\prod_{j=4}^{n}\int\mathrm{d}^2 z_j\,G^-_{-1} \bar{G}^-_{-1} \Phi_j} \ ,
\end{equation}
where the physical states that we will consider are given in \eqref{eq:physical-fields-w}:
\begin{equation} \label{eq:phi-j-expression}
    \Phi_j(x_j;z_j) = \delta^{(2)}_{w_j}(\gamma(z_j)-x_j) \delta_{w_j}^{(2)}(\theta(z_j)) \ .
\end{equation}
These vertex operators are written in terms of our fundamental free fields $(\beta,\gamma)$ and $(p,\theta)$ and we can then proceed to calculate their correlation functions. However, treating $\gamma$ as a free field ignores the point at infinity on the target sphere. As the worldsheet path integral is over maps $\gamma:\text{S}^2\to\text{S}^2$, the point at infinity on the target sphere will generically have $N=\text{deg}(\gamma)$ preimages. If we treat $\gamma$ as a meromorphic function on the worldsheet, these preimages arise as the poles of $\gamma$. In a free-field description, poles of $\gamma$ must arise as insertions of a vertex operator $D$ which has a simple pole in its OPE with $\gamma$. A natural candidate for such an operator is \cite{Frenkel:2005ku}
\begin{equation} \label{eq:d-operator}
D=G^-_{-1} \bar{G}^-_{-1} V^{w=-1}=\delta_2^{(2)}(p)\left|\oint\gamma\right|^{2}\delta^{(2)}(\beta) \ .
\end{equation}
The contour integral of $\gamma$ can be thought of either as the residue of $\gamma$ at the pole introduced by the vertex operator $D$, or as the action of the mode $\gamma_{-1}$ on $\delta^{(2)}(\beta)$. In order to take into account all the possible poles that $\gamma$ can have, we can introduce an arbitrary number of operators $D$ at points $\lambda_1,\ldots,\lambda_N$ and integrate over the locations. However, the resulting integral will vanish unless
\begin{equation}
\#\theta-\#p=\sum_{i=1}^{n}(w_i-1)+3-2N=1 \ ,
\end{equation}
which fixes the degree $N$ so that $\gamma$ can only be branched over $x=x_i$ by the Riemann-Hurwitz formula. With this discussion out of the way, we can compute the sphere correlation function using free-field methods, provided we compute the correlator
\begin{equation} \label{eq:sphere-corr}
\frac{1}{N!}\Braket{\prod_{a=1}^{N}\int\text{d}^2\lambda_a D(\lambda_a)\prod_{j=1}^{3} V^{w_j}(x_j;z_j)\prod_{i=4}^{n}\int\text{d}^2 z_i\,G^-_{-1} \bar{G}^-_{-1}V^{w_i}(x_i;z_i)} \ .
\end{equation}
Since every vertex operator in the above correlator is represented in the path integral language by a delta function restricting the behaviour of a field at a given point, it is actually possible to calculate the amplitude directly. We give the details in Appendix \ref{app:sphere}. The result is that the path integral reduces to a discrete sum over all covering maps branched over $x_j$ with ramification $w_j$, weighted by automorphism:\footnote{The calculation of Appendix~\ref{app:sphere} does not show the automorphism factors.}
\begin{equation} \label{eq:hurwitz-sphere}
\Braket{\Braket{\Phi_1\cdots \Phi_n}}_0=\sum_{\Gamma:\text{S}^2\to \text{S}^2} \frac{1}{|\text{Aut}(\Gamma)|} \ .
\end{equation}

\section{Conclusions and discussion}\label{sec:conclusions}

In this paper, we have constructed a string theory dual to chiral two-dimensional Yang-Mills theory at zero ’t Hooft coupling. Our construction proceeded in two steps. First we showed that chiral 2D YM can be written as a deformation of the trivial symmetric orbifold theory. (This is similar to what was already noted in \cite{Benizri:2025xmz}.) In a second step we used insights from the AdS/CFT correspondence to find a string dual of the trivial symmetric orbifold as a topological string on $\text{AdS}_3$ in the zero-radius limit. Implementing the same deformation on the worldsheet then gives a deformed topological string theory whose correlation functions reproduce those of free chiral 2D Yang-Mills theory. Importantly, the resulting worldsheet theory is rather simple, as it involves only free fields, and at least for the dual of 2D YM on the sphere and the torus, the worldsheet free-field description is powerful enough to allow for explicit computations.  At the same time, the deformation is rather unusual in that it involves multi-local deformation fields on the worldsheet. It is tempting to speculate that this is a feature of R-R-like backgrounds that are dual to gauge theories (as opposed to the NS-NS backgrounds that are dual to symmetric orbifold theories), see the discussion below eq.~(\ref{eq:worldsheet-deformation-operator-all}).

\vspace{0.5cm}

\noindent We conclude with a list of interesting open questions.

\paragraph{Non-zero coupling:} An immediate question is how our construction generalises to nonvanishing `t Hooft coupling $\lambda$. The resulting theory still admits a $1/N$ expansion, but the combinatorics involved is significantly richer \cite{Gross:1992tu,Gross:1993hu,Minahan:1992sk}. In fact, there are different combinatorial contributions due to non-zero $\lambda$. By expanding the quadratic Casimir, a particular contribution is $\lambda A \times (\text{number of boxes})$ in the exponent in \eqref{eq:pt-fn-formula}. 

One approach to constructing a string dual would be to consider a deformation of the topological string theory constructed in this paper by an appropriate marginal operator. While 2D Yang-Mills theory with non-zero coupling is neither topological nor conformal, it is still invariant under area-preserving diffeomorphisms. Thus, the deformation implemented on the worldsheet should have the same feature. A natural candidate for the specific non-zero $\lambda$ contribution mentioned above is to add the operator
\begin{equation}\label{eq:area-deformation}
\frac{\lambda}{2}\int_{\Sigma}\gamma^*\omega
\end{equation}
to the worldsheet action, where $\omega$ is the volume form on the target $\Sigma_T$. This area deformation was studied in \cite{Cordes:1994sd,Cordes:1994fc}, where the leading exponential area dependence and, after including contact terms, the area dependence associated with simple branch points were reproduced. More recently, this deformation was considered explicitly for $2$D YM on $\mathbb{T}^2$ in \cite{Komatsu:2025dqv,Komatsu:2025sqo}. We believe that this deformation indeed reproduces the simplest exponential $\lambda A$ dependence mentioned above, and it would be interesting to generalise \eqref{eq:area-deformation} to take into account all the other non-zero $\lambda$ effects.

\paragraph{Non-chiral Yang-Mills:} Another natural question is whether one can extend our worldsheet theory to the one which captures the $1/N$ expansion of \textit{full} 2D Yang-Mills theory, and not just the chiral part. Just as in the chiral case, the Gross-Taylor sum for full 2D Yang-Mills theory admits a clean expression in terms of maps from a worldsheet to $\Sigma_T$, but the set of allowed maps is now larger. In particular, the requirement that the map $\Sigma\to\Sigma_T$ is orientation-preserving is relaxed, and one can have maps of either orientation. In addition, these maps can have singularities which reverse the induced orientation.

Ho\v{r}ava \cite{Horava:1995ic} proposed a so-called rigid topological string description whose equation of motion demands the map $\gamma:\Sigma\to\Sigma_T$ to be harmonic rather than holomorphic. That is to say, integrating out the Lagrange multipliers in the action demands $\partial\overline{\partial}\gamma=0$ (for a flat metric, for instance), a condition which is solved by both holomorphic and anti-holomorphic maps. This idea has recently been revisited \cite{Aharony:2023tam,Aharony:2025owv}. It would be interesting to understand if our construction of the worldsheet dual to chiral 2D YM theory has a generalisation along the lines of Ho\v{r}ava's rigid topological string, and in particular whether the worldsheet theory has a meaningful holographic interpretation. The procedure described in \cite{Vafa:2004qa,Aganagic:2004js} seems to be relevant.

\paragraph{Non-perturbative effects:} The $1/N$ expansion of the partition function of 2D Yang-Mills theory (both chiral and non-chiral) is an asymptotic series and is subject to non-perturbative corrections, see \cite{Caselle:1993gc,Gross:1994ub,Lelli:2002gr,Okuyama:2018clk}. In the more familiar duality between string theory on $\text{AdS}_5\times\text{S}^5$ and supersymmetric Yang-Mills theory in four dimensions, these non-perturbative effects are captured by the inclusion of extended objects in the bulk, namely D-branes and giant gravitons \cite{Gaiotto:2021xce}. It would be interesting to understand what the string dual of these effects is in the framework of the $\text{AdS}_3$ topological string theory constructed in this paper, and whether they are related to the geometries that were found in \cite{Lee:2025veh,Lee:2026xzq}. 

\paragraph{Worldsheet duals to topological symmetric orbifolds:} Our topological string theory, before deformation, is dual to the simplest symmetric product orbifold CFT, namely the one with a trivial seed. It would be interesting to explore whether a similar construction could be used to find worldsheet duals to symmetric orbifolds of arbitrary TQFTs. A large class of such theories is based on the cohomologies of twisted $\mathcal{N}=(2,2)$ sigma models on K\"ahler manifolds $\mathcal{M}$. A natural candidate for the worldsheet dual would be a topological string theory whose target is a product of our topological $\text{AdS}_3$ model and $\mathcal{M}$. Much like the worldsheet theory on just $\text{AdS}_3$ is dual to Hurwitz theory, the theory on $\text{AdS}_3\times\mathcal{M}$ would be dual to the quantum cohomology of the (grand-canonical) symmetric product $\text{Sym}(\mathcal{M})$. A closely related construction has been suggested in the relationship between string theory on $\text{AdS}_3\times\text{S}^3\times\text{K}3$ and the quantum cohomology of the Hilbert scheme of $\text{K}3$ \cite{Lerche:2023wkj}. A different construction has also been suggested in \cite{Komatsu:2025dqv,Komatsu:2025sqo}.

\paragraph{Adding matter:} In this paper, we have considered pure $2$D YM. In \cite{Dijkgraaf:1997vv}, a correspondence between $\mathcal{N}=8$ supersymmetric $2$D YM theory with gauge group $\text{U}(N)$ and Type IIA string theory was identified. The gauge theory, which has $8$ scalars and $8$ fermions, in the IR regime is related to the symmetric orbifold of $8$ bosons and fermions. This correspondence has been studied more recently in \cite{Cho:2026jzs,Torres:2026vxx}. Understanding the relation between our construction and \cite{Dijkgraaf:1997vv} in detail might allow us to add matter to the dual worldsheet theory. As one needs a string theory that permits excitations of matter in its spectrum, we suspect that the $\mathcal{N}=4$ topological string of Berkovits-Vafa would be an ingredient in such a construction \cite{Berkovits:1994vy,Berkovits:1999im}.

\vspace{0.5cm}

\paragraph{Acknowledgements} We thank Suzanne Bintanja, Andrea Dei, Francesco Galvagno, Elliott Gesteau, Rajesh Gopakumar, Shota Komatsu, Suman Kundu, Prono\-besh Maity, Nathan McStay, Edward Mazenc, Beat Nairz,  Vit Sriprachyakul and Jan Troost for useful conversations. We also thank Francesco Galvagno for his collaboration at an early stage of this project. The work of MRG is supported by the Simons Foundation grant 994306 (Simons Collaboration on Confinement and QCD Strings). The work of BK is supported by the European Union under the Marie Skłodowska-Curie Action SS3DG (grant number 101277998). The work of KN is supported by the UK Engineering and Physical Sciences grant EP/Z000106/1; during his time at ETH he was also supported by the Swiss National Science Foundation (SNSF) via a personal grant of MRG.\\

\paragraph{Statement of AI usage} ChatGPT and Claude were used for reviewing the manu\-script, and in particular, we benefited from them in formulating the argument presented in Section~\ref{sec:tqft-deformation}. All calculations and arguments have been independently checked by the authors and we take responsibility for the content of this paper.

\appendix


\section{\boldmath Group identities}
\label{app:delta}

In this appendix, we discuss a few identities that we need in the main text. We will frequently use the fact that the irreducible representations of $\text{SU}(N)$ are labelled by Young diagrams. If the Young diagram has $n$ boxes, we will often denote the corresponding representation of $\text{SU}(N)$ as $R_n$; we will also write $Y_{R_n}$ for the corresponding $S_n$ representation.

\subsection{YM partition function}\label{app:YMpart}

In this appendix we sketch the derivation of eq.~(\ref{eq:delta-ym}). We begin by showing that $\Omega_n$, defined in eq.~(\ref{eq:omega-n}), commutes with all group elements in $S_n$, and hence equals a number in any irreducible representation of $S_n$. Suppose $\nu\in S_n$. Then we have 
\begin{align}
\nu\, \Omega_n &= \sum_{\sigma \in S_n} \left(\frac{1}{N}\right)^{b(\sigma)} \nu \sigma \\&= \sum_{\sigma^{\prime} \in S_n} \left(\frac{1}{N}\right)^{b(\sigma')} \sigma^{\prime}\, \nu = \Omega_n\, \nu \ , \nonumber
\end{align}
where $\sigma^{\prime}=\nu \sigma \nu^{-1}$, and we have used that $b(\sigma) = b(\sigma')$. By Schur's lemma, $\Omega_n$ is thus proportional to the identity in the irreducible representation $Y$, and we denote this proportionality constant by $\lambda_Y$. It then follows that 
\begin{equation}
\chi_Y(\Omega_n^k) = \lambda_Y^k \dim Y \ ,
\end{equation}
where $\dim Y$ is the dimension of the representation $Y$. This in particular implies that
\begin{equation} \label{eq:app-chi-omega-k}
\chi_Y(\Omega_n^k) = \frac{[\chi_Y(\Omega_n)]^k}{(\dim Y)^{k-1}} \ .
\end{equation}
Note that if $k<0$, we mean by $\Omega_n^k = (\Omega_n^{-1})^{-k}$, see Section~\ref{sec:review}. Using the $S_n$ identities
\begin{equation}
\sum_{h\in S_n} \chi_Y(h) \rho_Y(h^{-1}) = \frac{n!}{\dim Y}\,  \text{id}_Y \ , \quad \sum_{h\in S_n} \rho_Y(h g h^{-1}) = \frac{n!}{\dim Y} \, \chi_Y(g) \, \text{id}_Y \ ,
\end{equation}
where $\rho_Y$ is the action in the irreducible representation $Y$,
it is straightforward to show that 
\begin{equation} \label{eq:app-id1}
\sum_{s_l,t_l} \chi_Y\Big(g \prod_{l=1}^G s_l\, t_l\, s_l^{-1} t_l^{-1}\Big) = \Big( \frac{n!}{\dim Y} \Big)^{2G} \chi_Y(g) \ , \quad g \in S_n \ ,
\end{equation}
where $l\in\{1,\cdots,G\}$. Using that the group delta function can be written as 
\begin{equation} \label{eq:app-delta-function}
\delta(g) = \frac{1}{n!} \sum_Y (\dim Y) \, \chi_Y(g) \ ,
\end{equation}
the sum over the delta-functions in eq.~(\ref{eq:delta-ym}) becomes 
\begin{align}
Z_n \equiv \sum_{s_j,t_j\in S_n} \frac{1}{n!} \delta\Bigl(\Omega_n^{2-2G} \prod_{l=1}^G s_l t_l s_l^{-1} t_l^{-1}\Bigr) = \sum_Y \frac{\dim Y}{(n!)^2} \Big( \frac{n!}{\dim Y} \Big)^{2G} \chi_Y(\Omega_n^{2-2G}) \ , 
\end{align}
where we have used \eqref{eq:app-id1}. Together with eq.~\eqref{eq:app-chi-omega-k} this then implies that 
\begin{equation} \label{eq:ym-key}
\begin{aligned}
Z^{+}_{\text{YM}}(G,0,N)&= \sum_{n=0}^{\infty} N^{n(2-2G)}\, Z_n = \sum_{n=0}^{\infty} 
\Big( \frac{N^n}{n!} \Big)^{2-2G} \sum_{Y} \frac{\chi_Y(\Omega_n^{2-2G})}{(\dim Y)^{2G-1}}
\\
& =  \sum_{n=0}^{\infty} \sum_{Y} \Big( \frac{N^n \chi_Y(\Omega_n)}{n!} \Big)^{2-2G} = \sum_R (\dim R)^{2-2G}\ ,
\end{aligned}
\end{equation}
where we have used eq.~(\ref{2.4}) in the final step. This then establishes eq.~(\ref{eq:delta-ym}). 

\subsection{YM correlation functions}\label{app:A.2}
Recall the definition \eqref{eq:upsilon-cong-def},
\begin{equation} \label{eq:upsilon-cong-def-app}
    \Upsilon_{[v]}(U) = \sum_{n=0}^\infty \frac{g_s^{-c(v)}}{n!} \sum_{\sigma\in [v]_n \subset S_n}\Upsilon_{\sigma}(U) \ ,
\end{equation}
where if the cycle decomposition of $v$ is $v=(w_1)\cdots (w_p)$ with $w_j\geq 2$, one extends it to a permutation in $S_n$ by adjoining cycles of length $1$, and $c(v)$ is the total number of cycles in $S_n$. $[v]_n$ is the conjugacy class of $v$ regarded as an element of $S_n$.

Given $h$ permutations $v_j$ and $f$ gauge-invariant observables $\mathcal{O}_j$, we would like to calculate the correlators,
\begin{equation}
    \langle \prod_{j=1}^{h} \Upsilon_{[v_j]} \prod_{j=1}^{f} \mathcal{O}_j \rangle \ ,
\end{equation}
see eq.~\eqref{eq:branched-yang-mills-correlator}. This can be done using eqs.~\eqref{eq:inversion-formula}, \eqref{eq:ym-holes} and \eqref{eq:ym-with-holes} with $\lambda=0$.  Let us begin by writing\footnote{Here and below, by a slight abuse of notation, $\sum_{\{x_j\}\in \mathcal{I}}$ means $\sum_{x_1\in \mathcal{I}} \cdots \sum_{x_h\in \mathcal{I}}$ for a set $\mathcal{I}$.}
\begin{equation} \label{eq:upsilon-step1}
    \begin{split}
        \langle &\prod_{j=1}^{h} \Upsilon_{[v_j]} \prod_{j=1}^{f} \mathcal{O}_j \rangle = \sum_{\{n_j\}=0}^\infty \frac{g_s^{-\sum_{j=1}^{h}c(v_j)}}{n_1!\cdots n_h!} \sum_{\sigma_j\in [v_j]_{n_j}} \langle \prod_{j=1}^{h} \Upsilon_{\sigma_j} \prod_{j=1}^{f} \mathcal{O}_j \rangle = \\ &= \sum_{\{n_j\}=0}^\infty \frac{g_s^{-\sum_{j=1}^{h}c(v_j)}}{n_1!\cdots n_h!}  \sum_{\sigma_j\in [v_j]_{n_j}} \sum_{\{R_{n_j}\}} [\chi_{Y_{R_{n_1}}}(\sigma_1) \cdots \chi_{Y_{R_{n_h}}}(\sigma_h)] \langle \prod_{j=1}^{h} \chi_{R_{n_j}} \prod_{j=1}^{f} \mathcal{O}_j \rangle \ .
    \end{split}
\end{equation}
In the first equality we have used the definition \eqref{eq:upsilon-cong-def-app}, while the second equality follows from \eqref{eq:inversion-formula}. Next we use \eqref{eq:ym-with-holes} for the $h+f$ observables $\chi_{R_{n_j}}$ and $\mathcal{O}_j$ to obtain
\begin{align}
        \langle &\prod_{j=1}^{h} \chi_{R_{n_j}} \prod_{j=1}^{f} \mathcal{O}_j \rangle \\&= \int_{\text{SU}(N)} \prod_{j=1}^{h} \text{d}V_j \prod_{j=1}^{f} \text{d}U_j \sum_R (\dim R)^{2-2G-h-f} \prod_{j=1}^{h} [\chi_{R}(V_j) \chi_{R_{n_j}}(V_j^\dagger)] \prod_{j=1}^{f} [\chi_R(U_j) \mathcal{O}_j(U_j^\dagger)]\ . \nonumber
\end{align}
Substituting this back into \eqref{eq:upsilon-step1}, this becomes 
\begin{equation}
    \int_{\text{SU}(N)} \prod_{j=1}^{f} \text{d} U_j Z^+_{G,[v_1],\ldots,[v_h]}(U_1,\ldots,U_f) \prod_{j=1}^{f}\mathcal{O}_j(U_j^\dagger) \ ,
\end{equation}
where
\begin{equation} \label{eq:zcorr-int-1}
    \begin{split}
       Z^+_{G,[v_1],\ldots,[v_h]}&(U_1,\ldots,U_f) \\&= \sum_R (\dim R)^{2-2G-h-f} \int_{\text{SU}(N)} \prod_{j=1}^{h} \text{d} V_j \sum_{\{n_j\}=0}^\infty \frac{g_s^{-\sum_{j=1}^{h}c(v_j)}}{n_1!\cdots n_h!} \\ & \quad \quad \times \sum_{\sigma_j\in [v_j]_{n_j}} \sum_{\{R_{n_j}\}} \prod_{j=1}^{h} \chi_{Y_{R_{n_j}}}(\sigma_j) \prod_{j=1}^{h} [\chi_{R}(V_j) \chi_{R_{n_j}}(V_j^\dagger)] \prod_{j=1}^{f} \chi_R(U_j) \ .
    \end{split}
\end{equation}
Using
\begin{equation}
    \int_{\text{SU}(N)} \text{d}V \chi_R(V) \chi_S(V^\dagger) = \delta_{R,S} \ ,
\end{equation}
for irreducible representations $R$ and $S$, we can explicitly integrate over the $V_j$. In particular, we see that the Kronecker deltas $\delta_{R,R_{n_j}}$ enforce that all $n_j$ in \eqref{eq:zcorr-int-1} must be equal. Thus eq.~(\ref{eq:zcorr-int-1}) simplifies to 
\begin{equation} \label{eq:upsilon-step2}
    \begin{split}
        & Z^+_{G,[v_1],\ldots,[v_h]}(U_1,\ldots,U_f) \\ &= \sum_{n=0}^\infty \frac{g_s^{-\sum_{j=1}^{h}c(v_j)}}{(n!)^h} \sum_{\sigma_j\in [v_j]_n}\sum_{R_n} (\dim R_n)^{2-2G-h-f} \prod_{j=1}^{h} \chi_{Y_{R_n}}(\sigma_j) \prod_{j=1}^{f} \chi_{R_n}(U_j) \ .
    \end{split}
\end{equation}
Finally,  since  the characters are class functions, we find
\begin{equation} \label{eq:upsilon-step3}
    \begin{split}
        & Z^+_{G,[v_1],\ldots,[v_h]}(U_1,\ldots,U_f) \\ &= \sum_{n=0}^\infty \frac{g_s^{-\sum_{j=1}^{h}c(v_j)}}{(n!)^h} \sum_{R_n} (\dim R_n)^{2-2G-h-f} \prod_{j=1}^{h} |[v_j]_n| \chi_{Y_{R_n}}(v_j) \prod_{j=1}^{f} \chi_{R_n}(U_j) \ ,
    \end{split}
\end{equation}
where $[v_j]_n$ is the conjugacy class of $v_j$ in $S_n$. Note that the size of the conjugacy class $|[v_j]_n|$ inside the $S_n$ depends in general on $n$. This therefore reproduces  \eqref{eq:upsilon-cong-corr-general}.

\subsection{Relation to trivial symmetric orbifold correlators}\label{app:A.3}

In this appendix we derive the correlators of the trivial symmetric orbifold following \cite{Burnside1897,Dijkgraaf:1989pz}. We begin with eq.~\eqref{eq:grand-corr-formula},
\begin{equation} \label{eq:grand-corr-formula-app-1}
    \langle \prod_{l=1}^h \sigma_{[v_l]}(x_l) \rangle_{\text{grand}(\cdot)} =  \sum_{\Gamma:\Sigma_W \to \Sigma_T} \frac{g_s^{2g-2}}{|\text{Aut}(\Gamma)|} \ .
\end{equation}
The sum on the RHS can be rewritten, using eq.~\eqref{eq:gross-identity},
\begin{equation} \label{eq:grand-corr-formula-app-1-1}
\sum_{\Gamma:\Sigma_W \to \Sigma_T} \frac{1}{|\text{Aut}(\Gamma)|} = \sum_{p_i \in [v_i]_n} \sum_{s_l,t_l\in S_n} \frac{1}{n!} \, \delta\left(p_1 \cdots p_h \prod_{l=1}^G s_l t_l s_l^{-1} t_l^{-1} \right) \ ,
\end{equation}
where $[v_j]_n$ is the conjugacy class of $v_j$ in $S_n$, and the summation on the left-hand-side is over covering maps with fixed degree $n$. Using \eqref{eq:app-delta-function} and \eqref{eq:app-id1}, the delta function becomes 
\begin{equation} \label{app:int-1-app}
\sum_{\Gamma:\Sigma_W \to \Sigma_T} \frac{1}{|\text{Aut}(\Gamma)|} = \frac{1}{(n!)^2} \sum_{Y_n} (\dim Y_n) \sum_{p_i \in [v_i]_n} \left(\frac{n!}{\dim Y_n}\right)^{2G} \chi_{Y_n}(p_1 \cdots p_h) \ .
\end{equation}
Since characters are class functions, we have 
\begin{equation}
    \sum_{p\in [v]} \chi_{Y}(p g) = \frac{|[v]|}{\dim Y} \chi_Y(v) \chi_Y(g) \ ,
\end{equation}
which can be proven using Schur's lemma applied to $\sum_{p\in [v]} \rho_Y(p)$. Inserting this identity into \eqref{app:int-1-app}, we then find
\begin{equation} \label{eq:rel-id-1}
\sum_{\Gamma:\Sigma_W \to \Sigma_T} \frac{1}{|\text{Aut}(\Gamma)|} = \sum_{Y_n} \frac{1}{(n!)^h} \left( \frac{\dim Y_n}{n!} \right)^{2-2G-h} \prod_{j=1}^{h} |[v_j]_n| \chi_{Y_{n}}(v_j) \ .
\end{equation}
As regards the factor of $g_s^{2g-2} $ in (\ref{eq:grand-corr-formula-app-1}), we can use the 
Riemann-Hurwitz formula \eqref{eq:riemann-hurwitz} to rewrite $2g-2 = B - n(2-2G)$, thus leading to 
\begin{equation} \label{eq:trivial-symm-corr-formula-app}
    \langle \prod_{l=1}^h \sigma_{[v_l]}(x_l) \rangle_{\text{grand}(\cdot)} = \sum_{n=0}^{\infty} \sum_{Y_n} \frac{g_s^{B-hn}}{(n!)^h}\left(\frac{ g_s^{-n}\, \dim Y_n}{n!} \right)^{2-2G-h} \prod_{j=1}^{h} |[v_j]_n| \chi_{Y_n}(v_j) \ .
\end{equation}
This now agrees with the  $q\to 0$ limit of eq.~\eqref{eq:deformed-ym-corr-with-q}, provided we can show that the exponent in the prefactor of $g_s$ agrees, i.e.\ that 
\begin{equation}
B - h n = \sum_{j=1}^{h} b(v_j) - h n = - \sum_{j=1}^{h} c(v_j) \ . 
\end{equation}
However, this simply follows from the elementary identity 
\begin{equation}
b(v) + c(v) = n \ . 
\end{equation}


\section{\boldmath The chemical potential} \label{app:theta}

The aim of this appendix is to derive eq.~\eqref{eq:pt-fn-formula-un}, following 
\cite{Blau:1993tv,Blau:1993hj}. More specifically, we derive the partition function of a deformed $2$D YM theory with gauge group $\text{U}(N)$ on a Riemann surface with genus $G$, which we will denote as $\Sigma_T$. The starting point is an equivalent description of $2$D YM as a BF theory \cite{Witten:1991we,Witten:1992xu}
\begin{equation} \label{eq:BF-appendix}
    S_{\text{BF}} = -i \int_{\Sigma_T} \tr{B \wedge F} + \frac{g_{\text{YM}}^2}{2} \int_{\Sigma_T} \text{d}^2 x \sqrt{h} \, \tr{B^2} \ .
\end{equation}
In fact, upon integrating out $B$, it is straightforward to see that the action equals $S_{\text{YM}}$ in \eqref{eq:ym-action}. We want to calculate the partition function for the deformed theory with action 
\begin{equation}
    S^{\theta}_{\text{BF}} = S_{\text{BF}} - \frac{\theta}{4\pi} \int_{\Sigma_T} \text{d}^2 x \, \sqrt{h} R_h \tr{B} \ .
\end{equation}
More explicitly, we will calculate the partition function $Z_{\text{YM}}^{\text{U}(N)}$ using a path integral with measure $e^{-S^\theta_{\text{BF}}}$. 

Let us begin by introducing some notation. We denote the Lie algebra of $\text{U}(N)$ by $\mathfrak{g}=\mathfrak{u}(N)$, and its Cartan subalgebra by $\mathfrak{h}=\mathfrak{u}(1)^N$. We choose a Hermitian basis $\{t_j\}$ for $\mathfrak{h}$, and denote the root spaces associated to the roots $\alpha$ by $E_\alpha$. Moreover, if $S$ takes values in the Lie algebra $\mathfrak{g}$, we will denote by $S^{\mathfrak{h}}$ and $S^{\alpha}$ its components along $\mathfrak{h}$ and $E_\alpha$, respectively.

\paragraph{Abelianisation and gauge-fixing.} Suppose $B$ takes values in $\mathfrak{g}=\mathfrak{u}(N)$. Then $B$ is always conjugate to an element in the Cartan subalgebra. Thus locally we can always set $B^{\alpha}=0$ for any field $B$. This gauge-fixing procedure is called \textit{abelianisation} \cite{Blau:1993tv,Blau:1993hj}. In terms of a BRST procedure, let us expand 
\begin{equation} \label{eq:b-field-expansion}
    B = \sum_{j} B_j t_j + \sum_\alpha B_\alpha E_\alpha \ .
\end{equation}
In order to gauge-fix the action, one introduces ghost fields $b$, $c$ and $\bar{c}$ that take values in $\mathfrak{g}$, as well as a BRST operator $Q$ that acts as
\begin{equation}
Q B_\alpha = \left( \sum_j \alpha(t_j) B_j \right) c_\alpha \ , \quad Q c_\alpha = Q B_j = Q b_\alpha = 0 \ , \quad Q \bar{c}_\alpha = b_\alpha \ .
\end{equation}
Upon adding
\begin{equation}
    S_{\text{ghost}} = \int_{\Sigma_T} \text{d}^2 x \, \sqrt{h} \, \Bigl\{ Q , i\sum_\alpha \bar{c}_{-\alpha} B_\alpha \Bigr\} 
\end{equation}
to the action $S^\theta_{\text{BF}}$, the total action
\begin{equation}
    S_{\text{tot}} = S^\theta_{\text{BF}} + S_{\text{ghost}}
\end{equation}
is gauge-fixed and includes the Faddeev-Popov term. In order to see this, we note that
\begin{equation}
    S_{\text{ghost}} = i \int_{\Sigma_T} \text{d}^2 x \, \sqrt{h} \, \Bigl(\sum_\alpha b_{-\alpha} B_\alpha - \sum_\alpha \alpha(t_j) \bar{c}_{-\alpha} B_j c_\alpha \Bigr)\ .
\end{equation}
Performing the path integral over $b$ imposes the gauge-fixing condition $B_\alpha=0$, while the second term is the Faddeev-Popov ghost term, see \cite{Blau:1993hj} for a derivation. After gauge-fixing $B_\alpha=0$, the remaining terms in the action are
\begin{equation}
    \begin{split}
        S^{\theta}_{\text{fixed}} = &-i\int_{\Sigma_T} \text{d}^2 x \, \sqrt{h} \, \tr{B^{\mathfrak{h}} \star F^{\mathfrak{h}}} +\frac{g_{\text{YM}}^2}{2} \int_{\Sigma_T} \text{d}^2 x \, \sqrt{h} \, \tr{B^{\mathfrak{h}} B^{\mathfrak{h}}} \\
        &-\frac{\theta}{4\pi}\int_{\Sigma_T}\mathrm{d}^2x\sqrt{h}R_h\text{Tr}(B^{\mathfrak{h}})
        - i \int_{\Sigma_T} \text{d}^2 x \, \sqrt{h} \, \sum_\alpha \alpha(t_j) \bar{c}_{-\alpha} B_j c_\alpha \ .
    \end{split}
\end{equation}
The important point is that now only the \textit{Abelian} part of the field strength enters the action; in particular, one therefore has
\begin{equation} \label{eq:field-strength-abelian}
    F^{\mathfrak{h}} = \text{d} \mathcal{A}^{\mathfrak{h}} - i (\mathcal{A} \wedge \mathcal{A})^{\mathfrak{h}} \ ,
\end{equation}
where $\mathcal{A}$ is the gauge field.

\paragraph{Path integral along the roots.} It therefore remains to perform the 
path integral only over $B^{\mathfrak{h}}$, $\mathcal A$, $c$ and $\bar{c}$. Let us first focus on 
the path integral along the root components of the gauge field and the ghosts, ${\cal A}^\alpha$, $c^\alpha$ and $\bar{c}^\alpha$. This path integral can be computed using Hodge-decomposition and is carefully done in \cite{Blau:1993hj}. We will merely state the final result 
\begin{equation}
    |\Delta_{\alpha}| = |\det \text{ad}(B^{\mathfrak{h}})^{\chi(\Sigma_T)/2}| \ ,
\end{equation}
where $\chi(\Sigma_T)=2-2G$ is the Euler characteristic of $\Sigma_T$. Below we will discuss the overall sign of $\Delta_\alpha$ more precisely, which is not always $1$ as $\text{U}(N)$ is not simply connected, see below (B.34) in \cite{Blau:1993hj}.

\paragraph{Path integral along the Cartan sub-algebra.} It remains to perform the path integral over the field components along $\mathfrak{h}$. After the abelianisation discussed above, only the $\mathcal{A}^{\mathfrak{h}}$ component remains, and it describes a connection over an abelian bundle over $\Sigma_T$. Since the action only depends on the field strength, see  eq.~\eqref{eq:field-strength-abelian}, the saddle points are abelian connections that are classified by their Chern numbers
\begin{equation} \label{eq:chern-numbers}
    \frac{1}{2\pi} \int_{\Sigma_T} F_{j} = n_j\in\mathbb{Z} \ ,
\end{equation}
with $j=1,\ldots,N$. Effectively this means that we can replace $F_j$ by $2\pi n_j$ inside the action and sum over all $n_j$, see  \cite{Blau:1993hj} for a more careful explanation. The overall sign of $\Delta_\alpha$ is $\prod_{i<j} (-1)^{n_i-n_j} = (-1)^{(N-1) \sum_j n_j}$, see eq.~(B.34) and the second term in (B.23).\footnote{The factor $(-1)^{n_i-n_j}$ can be obtained by noting that the positive roots $\alpha$ appearing in eq.~(B.23) of \cite{Blau:1993hj} are labelled by $\epsilon_i-\epsilon_j$ with $i<j$, see below eq.~\eqref{eq:appendix-b-b14}. In particular, for $\text{SU}(N)$ this overall factor is $1$.} This then leads to 
\begin{align} \label{eq:appendix-b-eq1}
\sum_{n_1,\ldots,n_N\in\mathbb{Z}}&\int\mathrm{d}^NB^{\mathfrak{h}} \Delta_\alpha \\ &\times \exp\Big(\sum_{j=1}^{N}2\pi i n_jB_j-\frac{Ag_{\text{YM}}^2}{2}\text{Tr}(B^{\mathfrak{h}}B^{\mathfrak{h}})
+\theta\chi(\Sigma_T)\text{Tr}(B_jt_j)\Big)\ . \nonumber
\end{align}
In this expression, we integrate over \textit{constant} values of the Cartan elements $B^{\mathfrak{h}}$ as implied by the equations of motion for $\mathcal{A}^{\mathfrak{h}}$. We note that then the exponential leads to a product of delta functions:
\begin{equation}
\begin{split}
\sum_{n_1,\ldots,n_N\in\mathbb{Z}}&(-1)^{(N-1)\sum_j n_j} \exp\Bigl(\sum_{j=1}^{N}2\pi in_jB_j\Bigr)=\prod_{j=1}^{N}\sum_{s_j\in\mathbb{Z}}\delta\bigl(B_j+\frac{N-1}{2}-s_j\bigr)\ .
\end{split}
\end{equation}
Relabelling $m_j=s_j-\frac{N-1}{2}$, the remaining sum over $m_j$ is then
\begin{equation} \label{eq:appendix-b-b14}
\sum_{m_1,\ldots,m_N\in\mathbb{Z}-\frac{N-1}{2}}|\det\text{ad}(m_jt_j)^{\chi(\Sigma_T)/2}|\prod_{j=1}^{N}\exp\Bigl(-\frac{Ag_{\text{YM}}^2}{2}m_j^2+\theta\chi(\Sigma_T)\text{Tr}(m_jt_j)\Bigr)\ ,
\end{equation}
where $m_1>\cdots>m_N$. The final step is to write this sum in terms of the weights of the irreducible representations of $\mathfrak{g}$. Specifically, we define $\lambda=\sum_{j} \epsilon_j m_j$, where $\epsilon_j$ are the weights dual to $t_j$. The partition function then becomes
\begin{equation}
\sum_{\lambda}\prod_{\alpha}|\braket{\alpha,\lambda}^{\chi(\Sigma_T)/2}|\exp\left(-\frac{Ag_{\text{YM}}^2}{2}\braket{\lambda,\lambda}+\theta\chi(\Sigma_T) \lambda(\text{{\bf 1}})\right)\ , 
\end{equation}
where ${\bf I}$ is the central element inside $\mathfrak{u}(N)$. By writing $\lambda=\mu+\rho$ where $\rho$ is the Weyl vector, see eqs.~(2.85) and (2.86) in \cite{Blau:1993hj}, and taking into account the action of the Weyl group, this can be written as a sum over highest weights $\mu$, and therefore as a sum over irreducible representations of $\mathfrak{g}$. Moreover, one can write $C_2(R)$ and $C_1(R)$ in terms of $\mu$ and $\rho$ as\footnote{Note that $\rho({\bf I})=0$ because ${\bf I}$ is central.}
\begin{equation}
    C_2(R) = \braket{\mu,\mu+2\rho} \ , \quad C_1(R) = \mu({\bf I}) = \hbox{Tr} \Bigl( \sum_j m_j t_j \Bigr)\ .
\end{equation}
The rest of the calculation then proceeds as in that paper, and we conclude that, up to an overall renormalisation-dependent factor, the partition function equals 
\begin{equation}
\sum_{R}(\dim R)^{\chi(\Sigma_T)}\exp\Bigl(-\frac{g_{\text{YM}}^2A}{2}C_2(R)+\theta\chi(\Sigma_T)C_1(R)\Bigr)\ .
\end{equation}
This establishes \eqref{eq:pt-fn-formula-un} for Riemann surfaces with no boundaries, i.e.\ $h=0$. It remains to discuss the partition function with boundaries in \eqref{eq:pt-fn-formula-un}. In this case, we give a heuristic argument for eq.~\eqref{eq:pt-fn-formula-un} rather than going through the derivation step-by-step. As mentioned around eq.~\eqref{eq:b-field-expansion}, one can set $B^\alpha=0$ while the dependence on $B^{\mathfrak{h}}$ is quadratic. Having eq.~\eqref{eq:appendix-b-eq1}, we see that only constant values of $B^{\mathfrak{h}}$ contribute to the path-integral. Therefore, the $\theta$-dependence is obtained via setting $\tr{B}\mapsto C_1(R)$ in each representation. Performing the integral over the Ricci scalar (and boundary contribution) reproduces the Euler characteristic $(2-2G-h)$, and one gets the total extra contribution $e^{\theta (2-2G-h) C_1(R)}=q^{C_1(R) (2-2G-h)}$, see eq.~\eqref{eq:appendix-b-eq1}. This shows \eqref{eq:pt-fn-formula-un} for the case where there are boundaries.


\section{Sphere correlators}\label{app:sphere}
In this appendix, we want to calculate the correlation functions in eq.~\eqref{eq:sphere-corr}:
\begin{equation}
\frac{1}{N!}\Braket{\prod_{a=1}^{N}\int\text{d}^2\lambda_a D(\lambda_a)\prod_{j=1}^{3} V^{w_j}(x_j;z_j)\prod_{j=4}^{n}\int\text{d}^2 z_j\,G^-_{-1} \bar{G}^-_{-1}V^{w_j}(x_j;z_j)} \ .
\end{equation}
Inserting the definitions of $D$ in eq.~\eqref{eq:d-operator} and $V^{w_j}$ in eq.~\eqref{eq:physical-fields-w}, and focusing on the holomorphic part of the correlation function, we should calculate
\begin{equation}
\begin{split}
\frac{1}{N!}\bigg\langle\prod_{a=1}^{N}&\left(\int\mathrm{d}^2\lambda_a\, p\partial p\left(\oint\gamma\right)\delta(\beta)(\lambda_a)\right)\prod_{j=1}^{3}\delta_{w_j}(\theta)\delta_{w_j}(\gamma(z_j)-x_j)\\
\times&\prod_{j=4}^{n}\int\mathrm{d}^2z_j\,\delta_{w_j-1}(\theta)w_j\left(\frac{\partial^{w_j}\gamma}{w_j!}\right)\delta_{w_j}(\gamma(z_j)-x_j)\bigg\rangle\ .
\end{split}
\end{equation}
First, let us compute the unintegrated correlator. For fixed $\lambda_a,z_j$, evaluating the fermion correlator by Wick contractions gives, after simplification,\footnote{The results spelled out here hold up to phases, which cancel when combined with the right-moving correlator.}
\begin{equation}
\begin{split}
&z_{12}z_{23}z_{13}\prod_{a=1}^N\prod_{j=1}^{3}(\lambda_a-z_j)^{-2}\prod_{i=1}^{3}\prod_{j\neq i}(z_i-z_j)^{w_j-1}\prod_{a<b}(\lambda_a-\lambda_b)^{4}\\
&\hspace{2.5cm}\times\prod_{a,j}(\lambda_a-z_j)^{-2(w_j-1)}\prod_{i<j}(z_i-z_j)^{(w_i-1)(w_j-1)}\ .
\end{split}
\end{equation}
The remaining bosonic correlator localises onto covering maps with poles at $\lambda_a$. For a given covering map, the correlator takes the form
\begin{equation}
\prod_{a=1}^{N}\xi_a\prod_{j=4}^{n}(w_j a_j)\Braket{\prod_{a=1}^{N}\delta(\beta)\prod_{i=1}^{n}\delta_{w_i}(\gamma(z_i)-x_i)}\ ,
\end{equation}
where $\xi_a$ are the residues of the covering map and $a_j$ are the lowest Taylor-series coefficients of the covering map:
\begin{equation}
    \Gamma(z) \sim \frac{\xi_a}{z-\lambda_a} \ , \quad z\to \lambda_a \ ,
\end{equation}
and
\begin{equation}
    \Gamma(z) = x_j + a_j (z-z_j)^{w_j} + \mathcal{O}((z-z_j)^{w_j+1}) \ , \quad z \to z_j \ .
\end{equation}
The correlator of the delta functions was worked out in Appendix A of \cite{Knighton:2024qxd}, 
\begin{equation}
\begin{split}
\Braket{\prod_{a=1}^{N}\delta(\beta)\prod_{i=1}^{n}\delta_{w_i}(\gamma(z_i)-x_i)}=&z_{12}^{-1}z_{23}^{-1}z_{13}^{-1}(C_\Gamma)^2\prod_{i=1}^{n}(w_i a_i)^{-\frac{w_i+1}{2}}\\
&\times\prod_{j=4}^{n}\delta(z_j-\Gamma^{-1}(x_j))\prod_{a=1}^{N}\delta(\lambda_a-\Gamma^{-1}(\infty))\ .
\end{split}
\end{equation}
Here, as above, $a_j$ are the Taylor series coefficients of the covering map $\Gamma$, and $C_\Gamma$ is the coefficient that appears in
\begin{equation}\label{eq:covering-map-derivative}
\partial\Gamma=C_{\Gamma}\frac{\prod_{i=1}^{n}(z-z_i)^{w_i-1}}{\prod_{a=1}^{N}(z-\lambda_a)^2}\ .
\end{equation}
Thus, the integrated correlator reads
\begin{equation}
\begin{split}
\sum_{\Gamma}\bigg|&(C_\Gamma)^2\prod_{a=1}^{N}\xi_a\prod_{i=1}^{3}(w_i a_i)^{-\frac{w_i+1}{2}}\prod_{i=4}^{n}(w_i a_i)^{-\frac{w_i-1}{2}}\prod_{a=1}^{N}\prod_{j=1}^3(\lambda_a-z_j)^{-2}\prod_{i=1}^{3}\prod_{j\neq i}(z_i-z_j)^{w_j-1}\\
&\times\prod_{a<b}(\lambda_a-\lambda_b)^{4}\prod_{a,j}(\lambda_a-z_j)^{-2(w_j-1)}\prod_{i<j}(z_i-z_j)^{(w_i-1)(w_j-1)}\bigg|^2 = \sum_{\Gamma} 1 \ .
\end{split}
\end{equation}
In fact, using \eqref{eq:covering-map-derivative} and writing $\xi_a$ and $a_i$ in terms of $\lambda_a,z_i$, we find that the summand completely simplifies to $1$, and the integrated correlator simply counts the number of branched covering maps. Therefore, we get eq.~\eqref{eq:hurwitz-sphere}.

\makeatletter
\g@addto@macro\bfseries{\boldmath}
\makeatother

\advance\textheight by 1.0cm


\end{document}